\documentclass{article}

\usepackage{microtype}
\usepackage{graphicx}
\usepackage{booktabs}
\usepackage{multirow}
\usepackage{array}
\usepackage{amsmath,amssymb}
\usepackage{hyperref}

\usepackage[accepted]{mlsys2025}
\makeatletter
\renewcommand{\Notice@String}{Preprint.}
\hypersetup{pdfsubject={}}
\makeatother

\mlsystitlerunning{SymbioSys: Co-Adapting Agentic Workflows and LLM Serving Capacity}

\makeatletter
\g@addto@macro\normalsize{%
  \setlength\abovedisplayskip{5pt plus 1pt minus 2pt}%
  \setlength\belowdisplayskip{5pt plus 1pt minus 2pt}%
  \setlength\abovedisplayshortskip{2pt plus 1pt}%
  \setlength\belowdisplayshortskip{3pt plus 1pt minus 1pt}%
}
\makeatother
\begin{document}

\twocolumn[
\mlsystitle{SymbioSys: Co-Adapting Agentic Workflows and LLM Serving Capacity}

\mlsyssetsymbol{equal}{*}

\begin{mlsysauthorlist}
\mlsysauthor{Yufan Du}{ucla}
\mlsysauthor{Yuhang Du}{ucla}
\mlsysauthor{Chengxuan Wang}{ucla}
\mlsysauthor{Zishen Wan}{columbia}
\mlsysauthor{Shan Yu}{ucla}
\mlsysauthor{Xuanfei Ren}{wisc}
\mlsysauthor{Zifan He}{ucla}
\mlsysauthor{Zijian Ding}{ucla}
\mlsysauthor{Blaise Tine}{ucla}
\mlsysauthor{Jason Cong}{ucla}
\end{mlsysauthorlist}

\mlsysaffiliation{ucla}{University of California, Los Angeles, CA, USA}
\mlsysaffiliation{columbia}{Columbia University, New York, NY, USA}
\mlsysaffiliation{wisc}{University of Wisconsin--Madison, Madison, WI, USA}

\mlsyscorrespondingauthor{Yufan Du}{yufandu@g.ucla.edu}
\mlsyscorrespondingauthor{Jason Cong}{cong@cs.ucla.edu}

\mlsyskeywords{Machine Learning Systems, LLM Agents, LLM Serving}
\vskip 0.3in
\begin{abstract}
Large language models (LLMs) with multi-step agentic workflows can solve increasingly complex applications, but often incur high inference costs and long job completion times (JCT). Neither more nor less computation is always better: the appropriate workflow and model selection depend on task complexity, model capabilities, costs, and latencies that vary with load. Existing approaches typically optimize workflows for task quality and LLM serving for latency or cost separately. Recent efforts have begun to bridge this gap but rely on pre-collected quality and performance profiles, which cannot capture every task and changing serving states.
We present \textsc{SymbioSys}, a reasoning-guided LLM serving system that leverages LLMs' task understanding and reusable execution experience to jointly adapt workflows and model selection to task requirements and available resources. By learning this experience offline, \textsc{SymbioSys} enables lightweight online adaptation without repeated online search or model fine-tuning. In GPU-based serving experiments, \textsc{SymbioSys} matches or exceeds the best baseline's quality at every load level with up to 2.5$\times$ lower mean JCT than the fastest baseline, with gains across hardware settings and LLM families. On commercial APIs, it approaches the best-performing Claude model's quality at up to 2.1$\times$ lower inference cost.
\end{abstract}
\vspace{-0.3in}
\begin{quote}
\noindent\textbf{Project Link:} \url{https://github.com/Yufan-Du/SymbioSys-LLM-Serving}
\end{quote}
\vskip 0.12in
]
\printAffiliationsAndNotice{}

\section{Introduction}
Advances in large language models (LLMs) have enabled
increasingly complex tasks, from software engineering
to scientific discovery~\cite{yang2024sweagent,
lu2024aiscientist,novikov2025alphaevolve}.
Multi-step workflows extend these capabilities by
coordinating model calls and tools for planning,
execution, and verification~\cite{aflow,wang2024moa,shinn2023reflexion}.
Yet, these advances come at a steep cost:
complex workflows repeatedly invoke expensive models,
generating costly inference workloads and long job
completion times~\cite{zhu2025agentcompute,
chaudhry2026murakkab}.

\begin{figure}[!t]
    \centering
    \resizebox{0.9\columnwidth}{!}{
    \includegraphics[width=0.9\columnwidth]{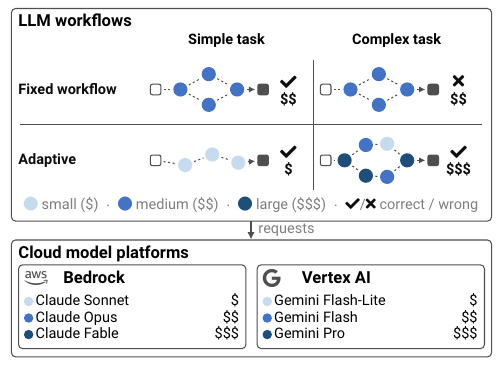}
    }
    \vspace{-.15in}
\caption{\textbf{The most efficient workflow depends
on both task requirements and available model resources.}
A fixed workflow may waste model calls on simple tasks
yet fail on more complex ones.
Circles denote model calls (colored by model tier);
squares denote task inputs and outputs.}
    \vspace{-.2in}
    \label{fig:back}
\end{figure}

Growing evidence from industry and academia reveals
substantial opportunities to reduce LLM computation
without sacrificing task quality.
Amazon Bedrock's Intelligent Prompt Routing (IPR)
reduces cost by 43.9\% while matching the quality
of the strongest Claude-family model~\cite{feng2025ipr},
showing that many requests can use cheaper models.
AgentSlimming and Agentless further demonstrate that
removing redundant agents or simplifying workflows
can substantially reduce cost while maintaining
or improving quality within an application~\cite{chen2026agentslimming,xia2025agentless}.
Yet, optimizing a workflow for an application does not
make it efficient for every task or serving state.
As Fig.~\ref{fig:back} illustrates, straightforward
tasks may need only a few inexpensive model calls,
while complex tasks benefit from additional steps
and stronger models.
Serving platforms offer models with different
capabilities, prices, and latencies.
The same workflow can therefore waste resources on
one task, fall short on another, or become inefficient under another serving state.

\begin{figure*}[t]
    \centering
    \includegraphics[width=\textwidth]{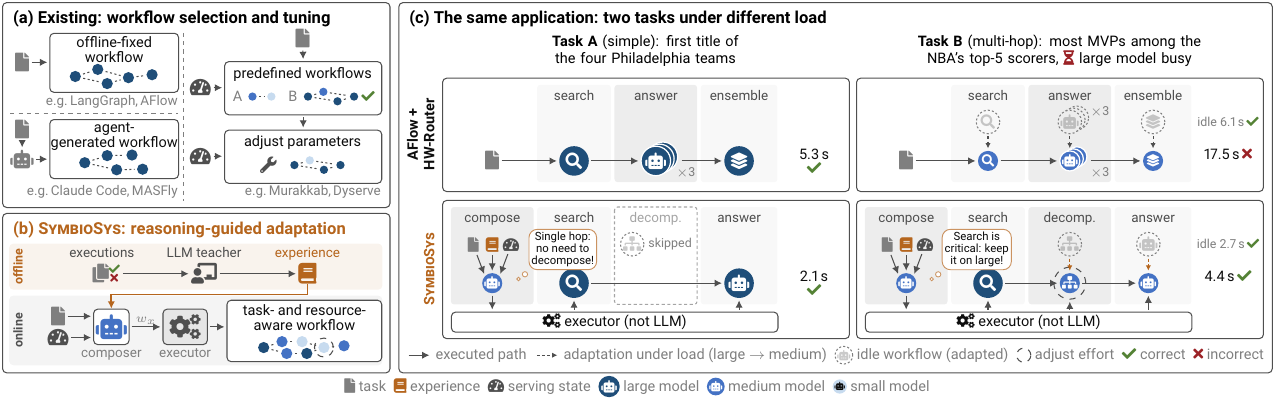}
    \vspace{-.29in}
\caption{\textbf{\textsc{SymbioSys} adapts workflows
to task requirements and serving states.}
(a) Existing approaches use offline-fixed or agent-generated workflows.
(b) \textsc{SymbioSys} learns reusable experience offline
to guide task-specific workflow adaptation online.
(c) For simple Task A, \textsc{SymbioSys} skips
unnecessary steps. For Task B under large-model
congestion, HW-Router downgrades all three steps
and produces an incorrect answer.
\textsc{SymbioSys} instead retains the large model
for critical evidence search while adapting other
steps, achieving a correct answer with lower latency.
Latencies are averaged over eight runs.}
    \vspace{-.15in}
    \label{fig:overview}
\end{figure*}

Existing work builds and optimizes LLM workloads across
the stack: developers specify workflows in
frameworks such as LangGraph~\cite{langgraph},
workflow optimizers refine their structure and
steps~\cite{aflow,masfly,chen2026agentslimming},
model routers select models for individual
requests~\cite{routellm,hwrouter,irtrouter},
and serving systems schedule requests and allocate
resources~\cite{kwon2023vllm,zheng2024sglang,
yu2026pythia,prism}.
Recent systems further connect these layers.
Murakkab optimizes workflow configurations, models,
and hardware using measured quality and
cost~\cite{chaudhry2026murakkab}, while Dyserve selects
models, verification, and backends for a given
workflow~\cite{qian2026dyserve}.
However, these approaches largely rely on profiled
configurations or predefined workflow structures,
limiting their ability to adapt to individual task
requirements and changing resources.
A task may benefit more from additional verification
than a stronger model, while the most efficient choice
also depends on the models and resources available.
\textbf{Efficient serving thus requires deciding not only
how to execute a workflow, but also how to adapt it
to each task and the available resources holistically.}

This motivates treating the \emph{workflow} as a whole:
its structure, what each step does and how much
effort it spends (its prompt instructions and
reasoning effort), and model selection.
These decisions must account for task requirements,
user preferences (e.g., quality, cost, and service
level objectives (SLOs)), and the available
\emph{serving resources}.
The latter includes LLMs with different capabilities
and prices, running on hardware with different
performance and serving loads.
Importantly, production traces reveal bursty demand
across models~\cite{yu2026pythia,prism}, where
heavy queueing can increase request latency
by orders of magnitude~\cite{goel2026qoserve}.
Our study further shows that even workflows with
similar accuracy can reverse their relative latency
under different serving states
(\S\ref{sec:prelim-elastic}).
Thus, resource awareness must inform not only which
models execute a workflow, but also which workflow
to execute.

Realizing this raises two challenges.
First, identifying which workflow changes preserve
or improve quality for different tasks and models
is difficult.
Different tasks may require additional evidence,
deeper reasoning, or verification, while even
successful workflows may contain redundant steps.
Evaluating the quality impact of these changes
requires costly workflow executions~\cite{aflow,masfly},
making exhaustive exploration across tasks,
workflows, and models impractical.
Second, workflow decisions are tightly coupled. A smaller model may need more verification, while different workflow steps may favor different models and efforts. Dyserve~\cite{qian2026dyserve} illustrates this coupling: jointly selecting models and verification policies improves accuracy from 60.0\% to 76.4\% over model-only optimization at nearly the same model service time.
Allowing workflow structure and per-step work to
change introduces further dependencies.
These choices must also reflect user preferences and changing serving states without expensive online search.

We present \textsc{SymbioSys}, a reasoning-guided
LLM serving system that adapts workflows to
task requirements, user preferences, and available
serving resources (Fig.~\ref{fig:overview}).
Rather than exploring expensive workflow choices
for every task online, \textsc{SymbioSys} learns
reusable experience offline to guide online decisions.
To preserve quality while improving efficiency,
Stage~I first explores effective workflows and
learns task-conditioned principles from execution
feedback.
Stage~II then learns model capabilities and guidelines
for adapting workflow structure, effort, and model
selection under different serving states and user
preferences.
During online serving, an LLM composer uses the incoming task,
learned experience, user preferences, and current
serving state to construct a task-specific workflow.
A non-LLM executor runs the workflow, while the
serving platform adjusts resource allocation.
This enables lightweight online adaptation without
repeated online search or model fine-tuning.
Our contributions are:
\vspace{-.1in}
{\setlength{\leftmargini}{1em}
\begin{itemize}
    \setlength{\itemsep}{1pt}
    \setlength{\parskip}{0pt}
    \setlength{\parsep}{0pt}

    \item We show that LLM workload demand itself is an
    important optimization opportunity in serving:
    tasks differ in the work needed for quality, while
    available resources change which effective workflow
    is most efficient.

    \item We develop \textsc{SymbioSys}, which learns
    task-conditioned workflow principles and
    resource-aware guidelines from offline
    executions, enabling fast, quality-aware adaptation
    of workflow structure, effort, and model selection
    for each incoming task.

    \item On GPU serving platforms, \textsc{SymbioSys}
matches or exceeds the best baseline's quality at every load level
with up to 2.5$\times$ lower mean JCT than the
fastest baseline, with gains extending across
hardware settings and LLM families.
On commercial APIs, it approaches the best-performing
Claude model's quality at up to 2.1$\times$ lower inference cost.

\end{itemize}
}
\vspace{-.05in}
\section{Preliminaries}
\label{sec:prelim}

\subsection{Why One Workflow Does Not Fit Every Task}
\label{sec:prelim-capability}

More elaborate workflows and stronger models can improve
task quality, but do they always justify their additional
cost? To investigate, we examine how different workflows
and model choices affect quality and job completion time
(JCT).

\begin{figure}[t]
    \centering
    \includegraphics[width=0.83\columnwidth]{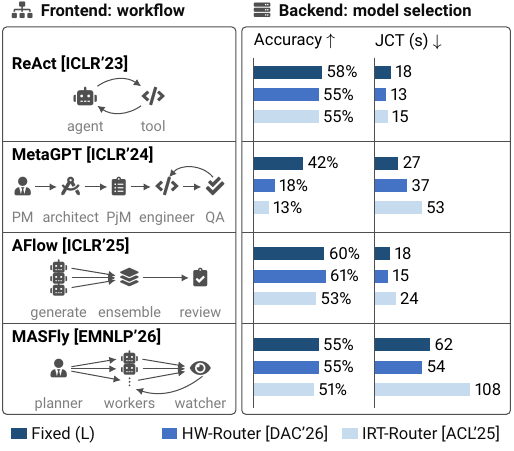}
    \vspace{-.2in}
    \caption{\textbf{Workflow and model selection.}
    Task accuracy and mean JCT for four workflows
    under three model-selection policies on 100
    BigCodeBench tasks (three-run means; Fixed (L):
    all calls on the large model).}
    \vspace{-.15in}
    \label{fig:flows}
\end{figure}

\textbf{Workflow and model selection.}
Agentic workflows differ widely in structure:
ReAct~\cite{react} uses a single agent loop,
MetaGPT~\cite{metagpt} five fixed roles,
AFlow~\cite{aflow} a searched multi-step workflow per
application, and MASFly~\cite{masfly} a multi-agent
workflow generated per task from learned experience. 
We compare these four workflows using either the
large model (L) for all calls or two model routers:
IRT-Router~\cite{irtrouter} selects models based on
predicted task difficulty and model capabilities,
while HW-Router~\cite{hwrouter} additionally considers
current serving latency.
Both select among small (S), medium (M), and large (L)
models for each call (setup is in \S\ref{sec:eval-setup}).
Fig.~\ref{fig:flows} challenges two common intuitions.
First, more elaborate computation is not necessarily better:
MASFly takes 3.4$\times$ longer than AFlow (62 vs.\ 18\,s)
yet achieves lower accuracy (55\% vs.\ 60\%).
Second, choosing cheaper models may not always save time, mainly due to hesitation. 
IRT-Router lowers MetaGPT's accuracy from 42\% to
13\% while increasing JCT from 27 to 53\,s.
In contrast, HW-Router improves AFlow's efficiency
without reducing quality. The value of a model choice
therefore depends on the workflow in which it is used.

\begin{figure}[t]
    \centering
    \includegraphics[width=0.9\columnwidth]{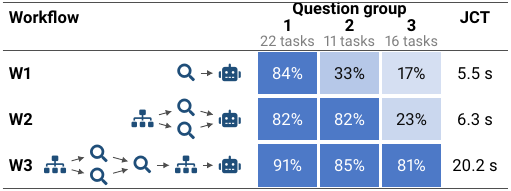}
    \vspace{-.15in}
    \caption{\textbf{Different tasks need different workflow steps.}
    Questions are grouped by the lightest workflow (W1--W3)
    that solves them in at least two of three runs; cells report success rates.}
    \vspace{-.2in}
    \label{fig:ladder}
\end{figure}

\textbf{Task-specific computation.}
These results reflect average performance across an
application, but does the same workflow work equally
well for every task? To find out, we run three workflows
of increasing structure on 100 FanOutQA~\cite{fanoutqa}
questions (Fig.~\ref{fig:ladder}):
\emph{single-pass} (W1) retrieves evidence and answers,
\emph{decompose} (W2) splits the question into parallel
sub-queries, and \emph{iterative} (W3) further re-plans
based on retrieved evidence.
We assign each question to the lightest workflow that
solves it in at least two of three runs, and report success rates per group.

Fig.~\ref{fig:ladder} reveals sharp differences across groups.
22 questions need only W1, while 11 and 16
require W2 and W3, respectively; the remaining 51 are not
reliably solved by any workflow, requiring stronger models or other workflow designs.
Success changes abruptly once the required step is present:
decomposition lifts Group~2 from 33\% to 82\%, and iterative
retrieval lifts Group~3 from 23\% to 81\%.
Yet, W3 takes 20.2\,s, versus 5.5\,s for W1.
Thus, tasks differ in \emph{which} steps they need:
extra steps are essential for some tasks but waste time
on others.
\vspace{.04in}
\noindent\fbox{%
\parbox{\dimexpr\columnwidth-2\fboxsep-2\fboxrule\relax}{%
\textbf{Insight 1.}
No single workflow works best for every task.
Easier tasks need fewer steps, while harder tasks require
specific additional ones. Model selection must also match
the workflow being executed.%
}}

\vspace{-0.1in}
\subsection{Workflow Choice Depends on Model Latency and Cost}
\label{sec:prelim-elastic}

\S\ref{sec:prelim-capability} shows that workflow design
and model selection jointly affect task quality.
But even when two workflows achieve similar quality,
which one to use further depends on
how quickly and cheaply their models can execute.

\begin{figure}[t]
    \centering
    \includegraphics[width=\columnwidth]{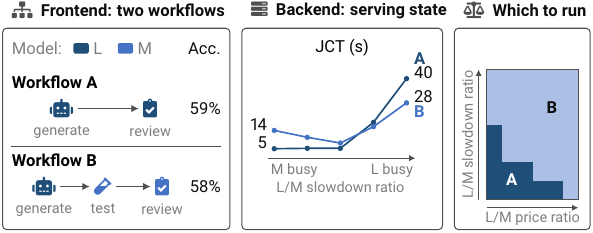}
    \vspace{-.2in}
    \caption{\textbf{Workflow choice under different model
latencies and prices.}
Workflows A and B achieve 59\% and 58\% accuracy
on BigCodeBench. The middle panel shows JCT under
different model-pool congestion levels, expressed as
the ratio of the large model's slowdown to the medium
model's (each is its per-token latency relative to
idle); the right
panel selects the workflow minimizing a weighted
sum of JCT and model usage cost, computed from
per-model token prices.}
    \vspace{-.2in}
    \label{fig:compositions}
\end{figure}

To illustrate, we construct two variants of
AFlow's~\cite{aflow} generate--review workflow
(Fig.~\ref{fig:compositions}).
Workflow A uses the large model (L) for generation and
review, achieving 59\% accuracy.
Replacing L with the medium model (M) for generation
reduces accuracy to 49\%.
Workflow B instead retains L for generation but adds
testing and conditional review using M, maintaining
comparable accuracy (58\%).
Thus, the two workflows achieve similar quality
while relying on different model resources.

These different resource demands become important
when serving states change.
When M is busy and L is idle, A finishes in 5\,s
versus B's 14\,s. When L becomes busy, the ranking
reverses: A takes 40\,s versus B's 28\,s.
Model prices introduce another trade-off: a workflow
that is faster may cost more when it relies more
heavily on an expensive model.
\vspace{.04in}
\noindent\fbox{%
\parbox{\dimexpr\columnwidth-2\fboxsep-2\fboxrule\relax}{%
\textbf{Insight 2.}
Even workflows with similar quality can have different
latency and cost. As model congestion and prices change,
the preferred workflow can change as well.%
}}
\vspace{-0.1in}
\subsection{Why Existing Optimizations Fall Short}
\label{sec:prelim-independent}
The previous sections show that the best workflow
depends on both the task and the current state of the
models it uses. Can existing optimizations capture
both dimensions?

Optimizing either the workflow or model selection
alone sees only half of the problem. Workflow optimizers such as AFlow~\cite{aflow}
and MASFly~\cite{masfly} search for effective structures
offline but are unaware of serving states, so they
cannot react when the models they rely on become
congested (Fig.~\ref{fig:compositions}). Model routers
adapt each call to model capability and load, but leave
the workflow structure fixed: HW-Router
keeps AFlow's quality but cuts MetaGPT's accuracy
from 42\% to 18\% (Fig.~\ref{fig:flows}).

Cross-layer systems go further.
Murakkab~\cite{chaudhry2026murakkab} jointly optimizes
workflow configurations and resource provisioning, while
Dyserve~\cite{qian2026dyserve} selects models,
verification, and backends for a given workflow.
These systems use execution profiles to adapt workflow
configurations or node assignments as serving states
change. Yet tasks within the same application need
different steps (Fig.~\ref{fig:ladder}).
Application-level profiles cannot reveal which task
needs which step, which costs quality
(\S\ref{sec:eval-results}).

Closing this gap requires deciding, for each task,
which steps, effort, and models to use under the current
serving state, without exploring alternatives for every
request. LLMs can read task semantics and propose such
decisions, but cannot reliably predict their effect on
quality from task descriptions alone, as
\S\ref{sec:eval-results} confirms; they need grounding
in how workflows and models actually behave on similar
tasks.
\vspace{.04in}
\noindent\fbox{%
\parbox{\dimexpr\columnwidth-2\fboxsep-2\fboxrule\relax}{%
\textbf{Insight 3.}
Optimizing workflows, model selection, or their
configurations from application-level profiles cannot
capture the needs of individual tasks. Efficient serving
requires per-task workflow decisions grounded in
execution experience and aware of the current serving
state.%
}}

\vspace{-0.1in}

\section{\textsc{SymbioSys}}
\label{sec:design}

\begin{table}[t]
\centering
\caption{\textbf{Inputs and decisions in \textsc{SymbioSys}.}
Workflow decisions are per task; serving resources are shared across applications.}
\label{tab:formulation}
\footnotesize
\setlength{\tabcolsep}{4pt}
\renewcommand{\arraystretch}{1.12}
\resizebox{0.9\columnwidth}{!}{
\begin{tabular}{@{}llp{0.57\columnwidth}@{}}
\toprule
\textbf{Category} & \textbf{Symbol} &
\textbf{Description} \\
\midrule
Application &
$\mathcal{D}_a,\mathcal{D}_a^{\mathrm{off}},Q_a,p_a$ &
Task distribution, learning set, quality
metric, and user preferences \\
Task &
$x,y$ &
Incoming task and generated answer \\
Resources &
$\mathcal{M},\mathcal{H},s_t$ &
Available models, hardware,
and current serving state \\
\midrule
Experience &
$\Theta_a$ &
Offline-learned $(\Theta_{a,\mathrm{I}},\Theta_{a,\mathrm{II}})$: template and
principles $(\mathcal T_a,\mathcal R_a)$; capability
knowledge and guidelines $(\mathcal K_a,\mathcal G_a)$ \\
\midrule
Workload &
$w_x=(V,E,\eta,\mu)$ &
Workflow: steps, dependencies, effort,
and model selection \\
Supply &
$r_t$ &
Serving capacity allocated
to each model \\
\bottomrule
\end{tabular}
}
\vspace{-.1in}
\end{table}
Guided by these insights, \textsc{SymbioSys} learns
task-conditioned (Insight~1) and resource-aware (Insight~2)
experience offline, and uses it to ground
per-task online decisions (Insight~3).
\vspace{-.1in}
\subsection{Problem Formulation}
\label{sec:formulation}

We consider a shared LLM serving platform supporting
multiple applications $\mathcal A$, such as coding,
mathematics, and research.
These applications differ in their reasoning processes, workflow steps, and quality objectives
~\cite{aflow,metagpt,lu2024aiscientist}.
Rather than assuming the same learned experience
applies to all applications, \textsc{SymbioSys}
learns experience separately for each application.
Specifically, each application $a\in\mathcal A$
receives tasks $x\sim\mathcal D_a$ and produces
an answer $y$, evaluated by an application-specific
quality metric $Q_a(x,y)$
(Table~\ref{tab:formulation}).
Users specify text preferences $p_a$ over quality,
completion time, and cost (e.g., ``prefer lower cost'').
Using a small set of representative tasks
$\mathcal D_a^{\mathrm{off}}$, disjoint from the tasks served online, \textsc{SymbioSys}
learns reusable experience $\Theta_a$ offline,
which guides adaptation to unseen tasks from
the same application without further learning.
New applications undergo their own offline learning
unless relevant experience can be reused.

Our goal is to determine \emph{what computation each
task should request}, given its requirements, user
preferences, and available serving resources.
We model this problem as two interacting sides: the
\emph{workload demand} that each task requests, and the
\emph{resource supply} that executes it.

\textbf{Workload demand.}
For each task $x$, a workflow $w_x=(V,E,\eta,\mu)$
specifies the computation to perform.
$V$ contains steps such as planning, coding, and
verification, while $E$ captures their dependencies.
For each step, $\eta$ defines its work and
\emph{effort}, i.e., its prompt instructions and
reasoning effort.
The model selection
$\mu:V_{\mathrm{LLM}}\rightarrow\mathcal{M}$
specifies which available LLM executes each
LLM-invoking step. Together, these decisions
determine what work is performed, how it is organized,
and which models execute it.

\textbf{Resource supply.}
The platform serves a set of models $\mathcal{M}$
on hardware resources $\mathcal{H}$, with supported
model--hardware mappings and configurations predefined.
Models differ in capabilities, prices, and execution
latencies. At time $t$, the serving state $s_t$
summarizes, for each model, its current load and its slowdown $\rho_m$, i.e., its current per-token
latency divided by its idle per-token latency (Appendix~F).
Since dedicating GPUs to every model can waste
resources under varying demand~\cite{prism},
multiple models may share the same GPU.
The platform can then switch which model runs on
that GPU according to workload demand, represented
by the resource allocation $r_t$.
Thus, supply informs workflow decisions,
and demand guides model switching.

\textbf{Optimization objective.}
For each task, \textsc{SymbioSys} selects a workflow
using the task, user preferences, offline-learned
experience, and current serving state:
\begin{equation}
\label{eq:workload-policy}
w_x = \pi_W(x,p_a,\Theta_a,s_t).
\end{equation}
Executing $w_x$ produces answer $y$, JCT $\ell(x)$, and model usage cost $C(x)$.
We optimize the quality--cost--latency trade-off
according to user preferences:
\begin{equation}
\label{eq:objective}
\max_{\pi_W}\;
\mathbb{E}_{a,x,t}
\left[
U_{p_a}\!\left(
Q_a(x,y),\ell(x),C(x)
\right)
\right],
\end{equation}
where the utility function $U_{p_a}$ scores
quality, JCT, and cost according to user preference $p_a$.
The expectation covers different applications, tasks, and varying serving states.

We evaluate two serving settings with different
resource objectives. On GPU serving platforms,
we study how workflow adaptation affects resource
contention and JCT.
On commercial APIs, where users pay per token
and backend serving states are beyond our control,
we focus on reducing inference cost.
Both settings aim to improve cost efficiency
while preserving task quality, following
Eq.~\eqref{eq:objective}.

\subsection{\textsc{SymbioSys} Overview}
\label{sec:overview}
\begin{figure}[t]
    \centering
    \includegraphics[width=\columnwidth]{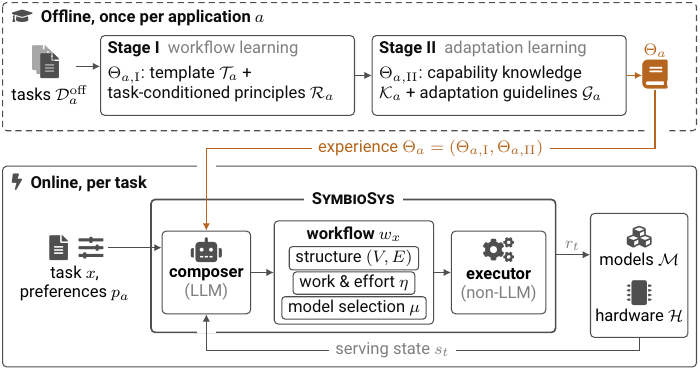}
    \vspace{-.15in}
\caption{\textbf{\textsc{SymbioSys} overview.}
During offline learning, Stages~I and~II learn what makes workflows
effective for different tasks and how to adapt them
to model capabilities and serving states,
extracting reusable experience.
During online serving, an LLM composer uses this experience,
task $x$, preferences $p_a$, and serving state
$s_t$ to construct workflow $w_x$.
An executor runs the workflow, while
the serving platform adjusts resource allocation
$r_t$.}
    \vspace{-.15in}
    \label{fig:system}
\end{figure}
LLMs can learn and reason from successful and failed executions,
extracting reusable insights to guide future decisions
without model fine-tuning~\cite{shinn2023reflexion,zhao2024expel}.
\textsc{SymbioSys} leverages this capability to learn
effective workflows and how to adapt them to task
requirements, model capabilities, and serving states.
It separates offline learning from
lightweight online adaptation
(Fig.~\ref{fig:system}).

Jointly exploring different tasks, workflows, model choices,
and serving states creates a large search space,
where efficiency improvements must also preserve quality.
We therefore divide offline learning into two stages:
first understand what workflow is effective, then explore how to adapt it to varying resources.
For each application $a$, \textbf{Stage~I} learns a workflow
template and task-conditioned principles
$\Theta_{a,\mathrm{I}}=(\mathcal T_a,\mathcal R_a)$
from representative tasks $\mathcal D_a^{\mathrm{off}}$.
\textbf{Stage~II} builds on this experience to learn
capability knowledge and adaptation
guidelines
$\Theta_{a,\mathrm{II}}=(\mathcal K_a,\mathcal G_a)$.
Together, they form reusable experience
$\Theta_a=(\Theta_{a,\mathrm{I}},\Theta_{a,\mathrm{II}})$.
\textbf{During online serving}, an LLM composer reasons over the incoming
task $x$, preferences $p_a$, learned experience
$\Theta_a$, and serving state $s_t$ to adapt
workflow structure, per-step effort, and model
selection (Eq.~\eqref{eq:workload-policy}).
A non-LLM executor runs the resulting workflow
$w_x$, while the serving platform adjusts resource
allocation $r_t$ as workload demand changes.
This avoids both repeated online search and costly offline training.

\begin{figure*}[t]
    \centering
    \includegraphics[width=\textwidth]{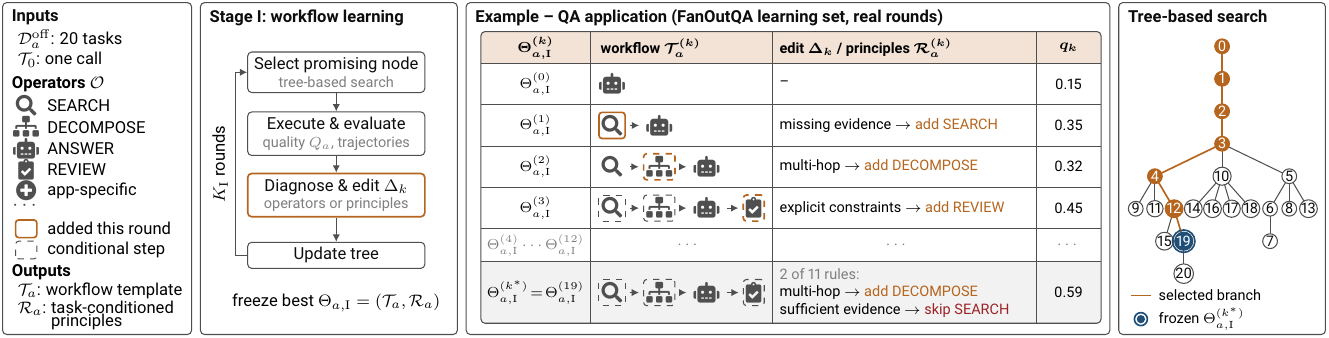}
    \vspace{-.25in}
     \caption{\textbf{Stage~I: quality-oriented workflow learning.} Execution-guided tree-based search explores workflow edits using
    successful and failed trajectories, learning a high-quality
    workflow template $\mathcal T_a$ and task-conditioned
    principles $\mathcal R_a$.}
    \vspace{-.15in}
    \label{fig:stage1}
\end{figure*}
\subsection{Stage I: Quality-Oriented Workflow Learning}
\label{sec:stage1}

Different tasks within an application require
different workflow steps to achieve high quality
(\S\ref{sec:prelim-capability}).
While AFlow~\cite{aflow} searches for an effective
workflow at the application level, Stage~I learns
task-conditioned workflow adaptations.
Beyond identifying missing steps from failed
executions, it also examines successful trajectories
to identify redundant work.
An LLM teacher uses both to refine a workflow
template $\mathcal T_a$ and derive task-conditioned
principles $\mathcal R_a$ for different kinds
of tasks (Fig.~\ref{fig:stage1}).
We use the platform's highest-capability model
for all calls to focus on workflow quality,
leaving resource trade-offs to Stage~II.

\textbf{Workflow exploration.}
For each application $a$, we initialize a
single-call workflow template $\mathcal T_0$
with no principles:
$\Theta_{a,\mathrm{I}}^{(0)}=(\mathcal T_0,\varnothing)$.
The template $\mathcal T_a$ is built from predefined
operators $o\in\mathcal O$, such as \textsc{Search},
\textsc{Decompose}, and \textsc{Review}.
Each operator is a tool or an LLM agent with an editable
prompt and reasoning effort (Appendix~E).
Alongside the template, we learn principles
$\mathcal R_a$ specifying when to add, skip, or
modify operators based on task features.
At iteration $k$, the candidate is represented
as $\Theta_{a,\mathrm{I}}^{(k)}
=(\mathcal T_a^{(k)},\mathcal R_a^{(k)})$.

\textbf{Execution-guided refinement.}
With $\Theta_{a,\mathrm{I}}^{(k)}$, an LLM composer instantiates a workflow for
every task in the learning set $\mathcal D_a^{\mathrm{off}}$,
with all calls on the idle large model. We execute these
workflows and measure the candidate's mean quality:
\begin{equation}
q_k=\frac{1}{|\mathcal D_a^{\mathrm{off}}|}
\sum_{x\in\mathcal D_a^{\mathrm{off}}}
Q_a(x,y_x^{(k)}).
\label{eq:stage1-quality}
\end{equation}
An LLM teacher then examines each task, its answer, the reference answer,
and execution trajectory, including intermediate outputs and 
per-step latency and cost. It looks for missing or ineffective
computation in failed executions and redundant steps in
successful ones, and checks whether they share common task features. For example, failures caused by certain types of insufficient evidence may
motivate adding \textsc{Search}, while correct answers that did
not use retrieved evidence may motivate skipping it. The teacher
proposes an edit $\Delta_k$ to the template or principles,
producing a child candidate.
To generalize beyond the learning set, edits must be expressed
as conditions on task features; edits containing
task-specific rules are returned for revision.

\textbf{History-guided search.}
Workflow improvements may require multiple edits,
and a change that initially fails to improve quality
may still lead to a better workflow.
We therefore organize exploration as a tree-based search. Each node is a candidate $\Theta_{a,\mathrm{I}}^{(k)}$ and each edge an
edit $\Delta_k$; the tree keeps alternative candidates, so exploration can
continue even when an edit initially fails. At each round, a
parent $i$ is drawn from the eligible nodes $\mathcal N$
(the top-ranked candidates by quality; Appendix~C.2) with probability
\begin{equation}
P(i)=\frac{\lambda}{|\mathcal N|}
+(1-\lambda)
\frac{\exp(\alpha q_i)}
{\sum_{j\in\mathcal N}\exp(\alpha q_j)},
\label{eq:stage1-selection}
\end{equation}
where $\lambda$ and $\alpha$ balance random exploration and
preference for higher quality.
Each child is evaluated once on $\mathcal D_a^{\mathrm{off}}$,
scored by Eq.~\eqref{eq:stage1-quality},
and added to the search tree. Its edit and outcome are also recorded in the
parent's \emph{edit history}, which informs later edits about previous trials.
After $K_{\mathrm I}$ rounds, we run the three best candidates $\mathcal N_3$
twice more and take the one with the highest three-run
mean quality $\bar q_k$:
\begin{equation}
\begin{aligned}
k^*&=\arg\max_{k\in\mathcal N_3} \bar q_k,\\
\Theta_{a,\mathrm{I}}&:=\Theta_{a,\mathrm{I}}^{(k^*)}
=(\mathcal T_a,\mathcal R_a).
\end{aligned}
\label{eq:stage1-output}
\end{equation}
This template and its principles initialize Stage~II.

\begin{figure*}[t]
    \centering
    \includegraphics[width=\textwidth]{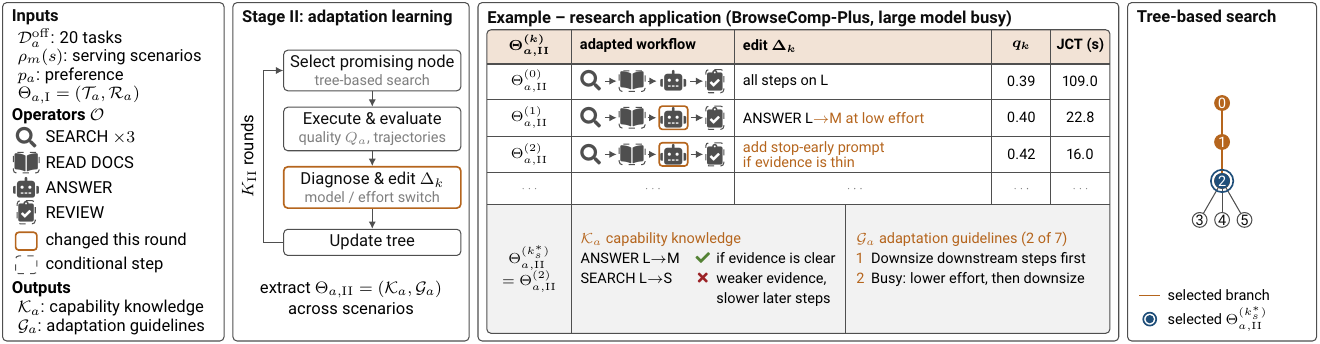}
    \vspace{-.25in}
    \caption{\textbf{Stage~II: resource-aware adaptation learning.}
Per sampled scenario, execution-guided tree-based search explores joint changes to workflow structure, effort, and model selection; experience across scenarios yields capability knowledge $\mathcal K_a$ and
adaptation guidelines $\mathcal G_a$. $\Theta^{(k)}_{a,\mathrm{II}}$ denotes the $k$-th adapted candidate in one scenario.}
    \label{fig:stage2}
    \vspace{-.2in}
\end{figure*}

\subsection{Stage II: Resource-Aware Adaptation Learning}
\label{sec:stage2}

As shown in \S\ref{sec:prelim-elastic}, model
capabilities, latencies, and costs create opportunities
to trade off workflow computation and resources.
These decisions are tightly coupled and require
joint optimization (\S\ref{sec:prelim-independent}).
Building on Stage~I's template $\mathcal T_a$ and
task-conditioned principles $\mathcal R_a$,
Stage~II explores the full model pool, jointly
adapting workflow structure, effort, and model
selection through execution feedback
(Fig.~\ref{fig:stage2}).

\textbf{Learning under varying congestion.}
Adapting workflows to changing serving states
requires understanding how model choices and workflow
changes affect both quality and latency.
Simply providing the serving state to an LLM composer
can lead to substantial quality loss
(Table~\ref{tab:exp3}), as effective adaptation
requires understanding model capabilities and how
workflow changes can compensate.
Stage~II therefore runs workflows under different
serving scenarios, allowing the LLM teacher
to learn from executions with poor quality or
excessive latency and identify better adaptations.
However, testing every possible congestion level
for every model is impractical.
We instead sample scenarios that vary the congestion
of frequently used models, whose latency has a
greater impact on the current workflows.
These levels are configurable. Even learning only at
these levels, \textsc{SymbioSys} shifts more
calls away from the large model under heavier load
(\S\ref{sec:eval-results}), showing some generalization.

We identify frequently used models based on their
share of LLM calls across current workflow candidates.
Let $u_m$ denote this share for model $m$, and
$\mathcal B=\{m\in\mathcal M:u_m\geq\tau_u\}$
the models whose share is at least a usage threshold $\tau_u$.
We randomly sample an unexplored serving scenario
$s$ by varying the congestion of models in
$\mathcal B$, keeping others idle:
\begin{equation}
\rho_m(s)\in
\begin{cases}
\Gamma, & m\in\mathcal B,\\
\{1\}, & m\notin\mathcal B,
\end{cases}
\quad
\Gamma=\{1,\rho_{\mathrm{mid}},\rho_{\mathrm{high}}\}.
\label{eq:stage2-congestion}
\end{equation}
Here $\rho_m(s)$ is the target slowdown of model
$m$ in scenario $s$.
We use three levels: idle ($1\times$), moderate ($\approx2\times$), and high ($\approx4\times$), induced by real background requests.

After learning under each scenario, we update
$\mathcal B$ as workflow model usage changes.
For example, Stage~I initially uses only the
large model, so we first explore its congestion.
If adaptations shift calls to smaller models,
we also explore their congestion, individually
and jointly with the large model.
We repeat this process until no unexplored scenario remains or a limit
of $J_{\mathrm{II}}$ scenarios is reached.

\textbf{Execution-guided adaptation.}
For each sampled serving scenario $s$, we run
$K_{\mathrm{II}}$ rounds of the tree-based search
described in \S\ref{sec:stage1}, starting from
Stage~I's learned experience $\Theta_{a,\mathrm{I}}$.
The teacher edits the adaptation experience
$\Theta^{(k)}_{a,\mathrm{II}}$, from which the composer
instantiates workflows evaluated on $\mathcal D_a^{\mathrm{off}}$
under the same serving scenario $s$.
Fig.~\ref{fig:stage2} illustrates this process
for one sampled scenario.
The LLM teacher receives user preferences $p_a$,
available operators $\mathcal O$, and execution
records containing task inputs, answers, quality
scores, intermediate outputs, model assignments,
effort, latency, and cost.
Its edits to $\mathcal K_a$ and $\mathcal G_a$ guide how the composer
jointly changes the workflow, effort, and models.

Importantly, model capability must be considered
alongside each step's role and inputs.
For example, Fig.~\ref{fig:stage2} shows that
when the large model is congested, a medium model
can handle the final \textsc{Answer} step with
less effort and similar quality when sufficient
evidence is available.
However, downgrading \textsc{Search} may weaken
the evidence used by downstream steps, so changing
models alone loses quality (\S\ref{sec:eval-results}).
The teacher learns when to switch models, cut
computation, or add checks from
successes and failures.

\textbf{Quality-constrained experience learning.}
For each scenario $s$, we select the candidate
maximizing the utility in Eq.~\eqref{eq:objective}
over $\mathcal D_a^{\mathrm{off}}$, subject to
preserving task quality:
\begin{equation}
\begin{aligned}
k_s^* = \arg\max_{k\in\mathcal F_s}\;
&\mathbb E_{x\sim\mathcal D_a^{\mathrm{off}}}
\bigl[
U_{p_a}\bigl(
Q_a(x,y),\\
&\qquad \ell(x),C(x)
\bigr)\bigr],\\
\mathcal F_s = \{k:\,
&q_k(s)\geq q_{\mathrm{ref}}(s)-\epsilon_Q\}.
\end{aligned}
\label{eq:stage2-best}
\end{equation}
Here $y$, $\ell(x)$, and $C(x)$ are the
execution outcomes of candidate $k$ under $s$, and $q_k(s)$ is its mean quality;
$q_{\mathrm{ref}}(s)$ is the mean quality of the
unadapted Stage~I workflow, and $\epsilon_Q$
is the tolerated quality loss.
As in Stage~I, results guide search,
and edits are recorded in the parent's edit history.

Across explored scenarios, the teacher combines
the best candidates $\Theta^{(k_s^*)}_{a,\mathrm{II}}$ and the other
explored adaptations into capability knowledge $\mathcal K_a$, describing
which models reliably perform different computation
(a smaller model is rated capable, capable with a check,
or not capable for a step; capable means its quality
loss stays within $\epsilon_Q$),
and adaptation guidelines $\mathcal G_a$, describing
how to adjust workflow steps, effort, and model
selection under different serving states.
Both capture reusable task and step conditions,
rather than fixed workflows for individual scenarios.
They form $\Theta_{a,\mathrm{II}}=(\mathcal K_a,\mathcal G_a)$,
completing the experience
$\Theta_a=(\Theta_{a,\mathrm{I}},\Theta_{a,\mathrm{II}})$
for online adaptation.

\subsection{Online Workflow Adaptation}
\label{sec:online}
\textbf{Experience-guided composition.}
For each incoming task $x$, an LLM composer
uses learned experience $\Theta_a$, user preferences
$p_a$, and current serving state $s_t$ to generate
a workflow $w_x=(V,E,\eta,\mu)$
Eq.~\eqref{eq:workload-policy}, without
execution-based search.
The gateway provides $s_t$ as a compact per-model
table of load and slowdown.
For example, Fig.~\ref{fig:overview}(c) shows
how the composer adjusts workflow steps, model
selection, and effort to task difficulty and
model congestion.

\textbf{Lightweight execution.}
The composer outputs the workflow $w_x$ as a compact
JSON (Appendix~G) specifying steps, dependencies, instructions,
effort, and model assignments. A non-LLM executor
(in Python) runs the workflow,
passes intermediate results, and sends model calls to the gateway.

\textbf{Resource provisioning.}
To handle varying demand across models, the serving
platform elastically adjusts model replicas $r_t(m)$
based on observed load and latency, following
existing approaches~\cite{prism,yu2026pythia}
(Appendix~B.5).
The measured serving state $s_t$ is fed back to
the LLM composer, allowing subsequent workflows
to adapt to resource availability and congestion.
All baselines on the GPU platform share the same provisioning
policy; commercial API resources remain provider-managed.
\section{Evaluation}
\label{sec:evaluation}
\subsection{Experimental Setup}
\label{sec:eval-setup}
\textbf{Benchmarks.}
On the GPU serving platform, we evaluate
\textsc{SymbioSys} across six benchmarks:
BrowseComp-Plus~\cite{browsecompplus} (deep research),
HotpotQA~\cite{hotpotqa} and FanOutQA~\cite{fanoutqa}
(question answering), HumanEval-Pro~\cite{humanevalpro}
and BigCodeBench-Instruct~\cite{bigcodebench} (coding),
and TravelPlanner~\cite{travelplanner} (planning).
Each benchmark uses 20 offline learning tasks and
100 disjoint evaluation tasks.
To assess whether workflow adaptation remains
beneficial with more capable commercial models,
we evaluate the Claude pool on two challenging
benchmarks: HLE~\cite{hle} (text-only questions)
and SciCode~\cite{scicode} (scientific coding).
Each uses 20 offline learning tasks and
50 disjoint evaluation tasks (Appendix~A).

\textbf{Models and infrastructure.}
We evaluate two serving settings with different resource
objectives.
For GPU serving, we use a node with eight
NVIDIA B200 GPUs (183 GB each), running
vLLM~\cite{kwon2023vllm} 0.31.0 on CUDA 13.0
and PyTorch 2.13.
The pool includes three Qwen models~\cite{qwen2025qwen3}:
Qwen3.6-35B-A3B (35B total, 3B active; small, S),
Qwen3.8-27B (27B dense; medium, M), and
Qwen3.8-Flash-Next (125B total, 6B active; large, L).
On dedicated GPUs, we use JCT as the cost instead of
assuming per-model prices.
Commercial serving instead has fixed per-token prices
and provider-managed resources, so there we focus on
inference cost, using Claude Haiku 5.5, Sonnet 5.5,
Opus 5.5, and Fable 5.1 (Table~\ref{tab:cost}; Appendix~B).

\textbf{Baselines.}
We compare four representative workflows:
ReAct~\cite{react}, MetaGPT~\cite{metagpt},
AFlow~\cite{aflow}, and MASFly~\cite{masfly},
each with all calls on the large model (Fixed (L))
or with HW-Router~\cite{hwrouter}; AFlow and MASFly
are also run with IRT-Router~\cite{irtrouter}.
We use their official implementations and default
configurations, following the original learning
and router calibration procedures.
Murakkab~\cite{chaudhry2026murakkab} uses its default
configuration, with its profiling budget capped to be
comparable to the other methods' learning
(Table~\ref{tab:learning-cost}).
All methods use the same offline task sets and
serving conditions, with Claude Opus 5.5 as the
teacher for learning-based methods.

\textbf{Load levels.}
We evaluate three load levels by injecting 300, 600,
and 900 requests over the first 300\,s (average arrival
rates of 1, 2, and 3 requests/s).
Following production traces~\cite{yu2026pythia,prism},
these volumes slow the large model's median per-token
latency under \textsc{SymbioSys} by about 4$\times$ (medium) and 7$\times$ (heavy).
Medium load uses all 600 evaluation tasks
(100 per benchmark); light load uses half,
while heavy load adds 300 repeats.
All loads represent the six benchmarks equally.
Poisson arrivals with the same tasks and times
are replayed for every method from an idle cluster.
Each request has a 900\,s limit (Appendix~B.4).

\textbf{Metrics.}
We measure quality using each benchmark's official
metric (binary success or partial credit, e.g., F1),
averaged equally across the six benchmarks and
reported as percentages (differences in points).
JCT includes composition,
queueing, model calls, and tools.
Requests unfinished after 900\,s receive zero quality
and a JCT of 900\,s.
Importantly, even without this cutoff (Fig.~\ref{fig:flows}),
these baselines achieve lower quality than AFlow,
showing that their quality gaps exist already.
Results average three runs.

\textbf{Hyper-parameters.}
The composer runs on the medium model with thinking disabled;
settings of the stages, composer,
and provisioning are in Appendices~C, G, and B.5.
\begin{figure}[t]
    \centering
    \includegraphics[width=\columnwidth]{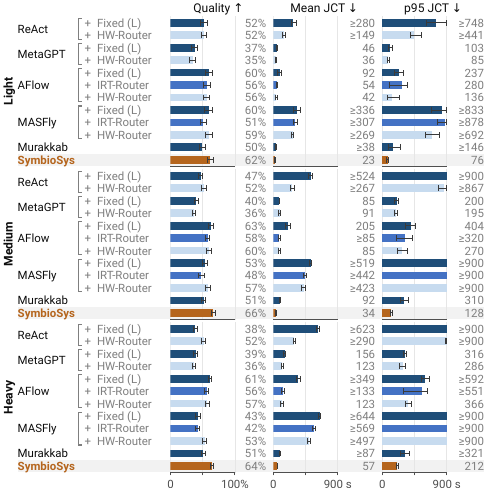}
    \vspace{-.25in}
\caption{\textbf{End-to-end quality and latency
across three load levels.}
Task quality, mean JCT, and p95 JCT under
light (300 requests), medium (600), and heavy (900)
load, averaged over three runs; error bars show
95\% confidence intervals.
Quality varies across loads because each uses a
different task set and requests unfinished after
900\,s receive zero quality ($\geq$ marks the resulting
JCT lower bounds). Full results: Appendix~H.}
    \vspace{-.15in}
    \label{fig:exp1-main}
\end{figure}
\subsection{Experimental Results}
\label{sec:eval-results}
\textbf{End-to-end performance.}
We first evaluate whether adapting workload demand improves the quality--latency trade-off beyond workflow optimization, model routing, and cross-layer serving. Fig.~\ref{fig:exp1-main} shows that \textsc{SymbioSys} matches or exceeds every baseline's quality while achieving the lowest mean and p95 JCT across all three load levels. In contrast, existing approaches often sacrifice quality for lower latency. At medium load, AFlow + Fixed (L) achieves 63\% quality with a JCT of 205\,s; HW-Router reduces JCT to 85\,s but lowers quality to 60\%, while Murakkab achieves only 51\% quality at 92\,s. \textsc{SymbioSys} instead reaches 66\% quality in just 34\,s. This advantage persists across loads, with 12--15 points higher quality and 1.5--2.7$\times$ lower mean JCT than Murakkab. The gains also hold across individual benchmarks: compared with AFlow, the highest-quality baseline, \textsc{SymbioSys} is faster on every benchmark and load, matches its quality on four benchmarks, and outperforms it on two. The LLM composer adds only 2.3\,s per task at medium load (6.6\% of mean JCT; Appendix~G).

\textbf{Offline learning cost.}
Table~\ref{tab:learning-cost} reports the one-time
learning cost across six applications.
\textsc{SymbioSys} uses 14,262 local model calls
and 164 teacher calls, with just \$42.3 in teacher
API cost.
Compared with AFlow (\$15.7) and MASFly (\$30.3),
this additional learning also covers model capabilities
and varying serving states, beyond workflow quality.
Murakkab spends only \$0.3 on LLM orchestration,
but relies on profiled configurations rather than
learning from task-level execution failures,
achieving substantially lower quality
(51\% vs.\ 66\% under medium load).

\begin{table}[t]
\centering
\caption{\textbf{One-time offline learning cost across
six applications.}
Local model calls and input/output tokens (in millions),
and offline teacher LLM calls, tokens, and API (Claude Opus 5.5) costs.
Offline LLM usage refers to teacher-guided learning
for AFlow, MASFly, and \textsc{SymbioSys}, but
one-shot workflow orchestration for Murakkab.
\textsc{SymbioSys} includes both learning stages.}
\label{tab:learning-cost}
\footnotesize
\setlength{\tabcolsep}{2.5pt}
\resizebox{0.85\columnwidth}{!}{
\begin{tabular}{@{}lrrrrr@{}}
\toprule
 & \multicolumn{2}{c}{Local LLM}
 & \multicolumn{3}{c}{Teacher} \\
\cmidrule(lr){2-3}\cmidrule(lr){4-6}
System & Calls & In / out (M)
& Calls & In / out (M) & Cost (\$) \\
\midrule
AFlow & 11,306 & 49.5 / 9.1
& 140 & 1.1 / 0.6 & 15.7 \\
MASFly & 6,357 & 46.7 / 2.6
& 304 & 1.9 / 1.2 & 30.3 \\
Murakkab & 9,592 & 61.3 / 14.9
& 6 & 0.05 / 0.003 & 0.3 \\
\textsc{SymbioSys} & 14,262 & 86.3 / 7.0
& 164 & 3.5 / 1.4 & 42.3 \\
\bottomrule
\end{tabular}
}
\vspace{-.15in}
\end{table}
\begin{figure}[t]
    \centering
    \includegraphics[width=\columnwidth]{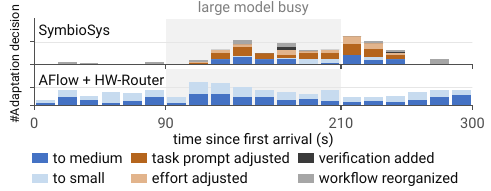}
    \vspace{-.25in}
    \caption{\textbf{Workflow adaptation under transient
    large-model congestion.}
    The large-model pool is made busy for 120\,s
    (shaded interval). Bars show the number and
    types of adaptation decisions per 15\,s window
    for the same request trace.}
    \vspace{-.2in}
    \label{fig:exp4-step}
\end{figure}
\begin{table}[t]
\centering
\caption{\textbf{Model-pool demand and serving performance.}
Median per-model slowdown $\rho_m$ and share of model calls on S/M/L pools (\textsc{SymbioSys} includes its composer call), with quality and mean JCT
under medium and heavy load; ``--'' marks an unused pool.}
\label{tab:exp2}
\setlength{\tabcolsep}{3pt}
\footnotesize
\resizebox{\columnwidth}{!}{
\begin{tabular}{@{}llcccc@{}}
\toprule
Load & System & Slowdown $\rho_m$ S/M/L ($\times$)
& Calls S/M/L (\%) & Quality & JCT (s) \\
\midrule
\multirow{5}{*}{Medium}
 & AFlow + Fixed (L) & -- / -- / 10.0
 & 0 / 0 / 100 & 63\% & 205 \\
 & AFlow + HW-Router & 2.7 / 1.8 / 6.3
 & 27 / 31 / 42 & 60\% & 85 \\
 & Murakkab & 1.9 / -- / 12.2
 & 22 / 0 / 78 & 51\% & 92 \\
 & \textsc{SymbioSys} & 1.3 / 1.6 / 4.2
 & 8 / 33 / 60 & 66\% & 34 \\
 & \quad w/o serving state & -- / 1.3 / 6.8
 & 0 / 27 / 73 & 64\% & 43 \\
\midrule
\multirow{5}{*}{Heavy}
 & AFlow + Fixed (L) & -- / -- / 31.7
 & 0 / 0 / 100 & 61\% & $\geq$349 \\
 & AFlow + HW-Router & 3.4 / 2.5 / 9.0
 & 34 / 38 / 27 & 57\% & 123 \\
 & Murakkab & 1.7 / 2.9 / 10.6
 & 21 / 12 / 67 & 51\% & $\geq$87 \\
 & \textsc{SymbioSys} & 1.5 / 1.8 / 7.0
 & 13 / 30 / 57 & 64\% & 57 \\
 & \quad w/o serving state & -- / 1.4 / 13.1
 & 0 / 26 / 74 & 63\% & 81 \\
\bottomrule
\end{tabular}}
\vspace{-.15in}
\end{table}
\textbf{Why workflow adaptation matters.}
Fig.~\ref{fig:exp4-step} illustrates how systems respond
to 120\,s of large-model congestion.
While AFlow + HW-Router can only redirect model calls,
\textsc{SymbioSys} can also adjust prompts and reasoning
effort, introduce verification, and reorganize workflow steps.
Table~\ref{tab:exp2} shows why this flexibility matters.
Under medium load, HW-Router shifts more calls away from
the large model than \textsc{SymbioSys}
(42\% vs.\ 60\% on L), but its fixed workflow still
yields lower quality (60\% vs.\ 66\%) and longer JCT
(85 vs.\ 34\,s).
Murakkab instead relies on profiled configurations,
placing 78\% of calls on L and experiencing
12.2$\times$ slowdown (vs.\ 4.2$\times$),
with only 51\% quality and 92\,s JCT.
Serving-state awareness is also essential:
removing it leaves 73--74\% of calls on L and
increases JCT from 34 to 43\,s under medium load
and from 57 to 81\,s under heavy load,
despite changing quality by at most 2 points.
Together, these results show that effective adaptation
requires jointly shaping workflow demand and model
selection around task requirements and serving conditions.
\begin{table}[t]
\centering
\caption{\textbf{Component ablation under medium load.}}
\label{tab:exp3}
\setlength{\tabcolsep}{3pt}
\resizebox{\columnwidth}{!}{%
\begin{tabular}{@{}lrr@{\hspace{12pt}}lrr@{}}
\toprule
Variant & Quality $\uparrow$ & JCT (s) $\downarrow$
& Variant & Quality $\uparrow$ & JCT (s) $\downarrow$ \\
\midrule
\multicolumn{3}{@{}l}{\emph{Without execution-guided learning}}
& \multicolumn{3}{@{}l@{}}{\emph{Restricted adaptation}} \\
Single call
& 38\% & 13
& Model selection only
& 61\% & 35 \\
LLM-generated workflow
& 46\% & 109
& Model selection + workflow
& 63\% & 41 \\
\multicolumn{3}{@{}l}{\emph{Without Stage II experience}}
& Model selection + effort/prompt
& 63\% & 33 \\
Stage I only (all large)
& 64\% & 48
& Workflow only
& 64\% & 43 \\
Stage I + HW-Router
& 58\% & 43
& & & \\
Stage I + serving state
& 55\% & 25
& \multicolumn{3}{@{}l@{}}{\emph{Full system}} \\
MASFly + serving state
& 59\% & 404
& \textsc{SymbioSys}
& \textbf{66\%} & \textbf{34} \\
\bottomrule
\end{tabular}%
}
\vspace{-.15in}
\end{table}

\textbf{Component ablation.}
Table~\ref{tab:exp3} examines the necessity of
\textsc{SymbioSys}'s key components.
First, execution-guided learning is essential:
a single LLM call achieves only 38\% quality,
while directly generating workflows reaches
46\% at 109\,s.
In contrast, Stage~I learns workflows that
achieve 64\% quality in 48\,s.
Second, serving-state awareness alone cannot
replace Stage~II's resource capability experience.
HW-Router and a serving-state-aware composer
reduce JCT to 43 and 25\,s but lower quality
to 58\% and 55\%, respectively, by assigning
steps to models that cannot reliably handle them.
Even with serving-state information, MASFly
achieves only 59\% quality at 404\,s.
Third, workflow and model decisions must be
adapted jointly.
Model selection alone or with effort/prompt
achieves 35 and 33\,s but only 61\% and 63\% quality,
as changing models without restructuring workflows
can compromise quality.
Workflow adaptation alone or with model selection
maintains 64\% and 63\% quality but takes
43 and 41\,s, leaving opportunities to reduce
reasoning and verification costs.
Joint adaptation instead matches workflow steps
and reasoning effort to model capabilities and costs,
achieving 66\% quality in 34\,s.
Stage~I provides much of the speedup
(48 vs.\ AFlow's 205\,s at similar quality),
while Stage~II cuts JCT by another 1.4$\times$
and adds 2 quality points.
Stage~I's gain is itself resource-aware, matching each
task's computation to model capability (\S\ref{sec:stage1}).

\textbf{Generalization to commercial model APIs.}
We also evaluate whether workflow adaptation
extends beyond GPU serving platforms, where API prices
rather than GPU congestion determine resource costs.
Table~\ref{tab:cost} compares \textsc{SymbioSys} with Claude Code.
On SciCode, \textsc{SymbioSys} reaches 66.1\% quality
(Opus 5.5: 67.5\%) while reducing cost from
\$0.304 to \$0.144 per task (2.1$\times$).
On HLE, it approaches Opus quality
(57.3\% vs.\ 58.0\%) at 2.1$\times$ lower cost.
Fable 5.1 scores below Opus 5.5: its rigorous reasoning
over-complicates tasks Opus solves heuristically, and its
biology and cybersecurity safeguards make some answers
conservative.
Stronger models thus do not always suit every task.
\textsc{SymbioSys} primarily selects Opus and Sonnet,
while reducing reasoning effort for less critical steps
to preserve quality at lower cost.
\begin{table}[t]
\centering
\caption{\textbf{Quality--cost trade-offs on commercial
Claude APIs.}
HLE and SciCode, 50 tasks each. Costs are inference dollars per task; learning is a one-time expense. Claude Code baselines
use effort xhigh. P50 is the median task latency, for
reference only: commercial serving load is outside our
control and affects latency.}
\label{tab:cost}
\setlength{\tabcolsep}{4pt}
\footnotesize
\resizebox{\columnwidth}{!}{
\begin{tabular}{@{}lcccccccc@{}}
\toprule
& \multicolumn{4}{c}{HLE}
& \multicolumn{4}{c}{SciCode} \\
\cmidrule(lr){2-5}\cmidrule(lr){6-9}
System & Quality & \$/task & P50 & Learning
& Quality & \$/task & P50 & Learning \\
\midrule
Claude Code (Fable 5.1)
& 54.0\% & \$1.550 & 105\,s & --
& 66.3\% & \$1.354 & 156\,s & -- \\
Claude Code (Opus 5.5)
& 58.0\% & \$0.205 & 24\,s & --
& 67.5\% & \$0.304 & 59\,s & -- \\
Claude Code (Sonnet 5.5)
& 50.0\% & \$0.180 & 25\,s & --
& 62.4\% & \$0.129 & 41\,s & -- \\
Claude Code (Haiku 5.5)
& 40.7\% & \$0.089 & 57\,s & --
& 58.0\% & \$0.021 & 94\,s & -- \\
\midrule
\textsc{SymbioSys} (prefer quality)
& 57.3\% & \$0.096 & 16\,s & \$29
& 66.1\% & \$0.144 & 34\,s & \$63 \\
\textsc{SymbioSys} (prefer cost)
& 56.7\% & \$0.063 & 17\,s & \$14
& 64.4\% & \$0.078 & 19\,s & \$28 \\
\bottomrule
\end{tabular}}
\vspace{-.15in}
\end{table}

\begin{table}[t]
\centering
\caption{\textbf{Generality across GPU types and model families.}
Quality (\%) / mean JCT (s) on AMD GPUs.
$^{*}$Mixed: MiniCPM / Qwen / Gemma as S / M / L.
Light, medium, and heavy load inject 100, 200, and 300 requests.
Setup details are in Appendix~I.}
\label{tab:amd}
\vspace{.04in}
\setlength{\tabcolsep}{3pt}
\resizebox{0.95\columnwidth}{!}{%
\begin{tabular}{@{}lcc@{\hspace{12pt}}lcc@{}}
\toprule
\multicolumn{3}{@{}l}{\emph{Heterogeneous: MI300X + MI250}}
& \multicolumn{3}{l@{}}{\emph{Model families: MI300X}} \\
\cmidrule(lr){1-3}\cmidrule(l){4-6}
Load & \textsc{SymbioSys} & \shortstack{AFlow +\\HW-Router}
& Pool & \textsc{SymbioSys} & \shortstack{AFlow +\\HW-Router} \\
\midrule
Light  & 50\% / 158\,s & 40\% / 387\,s & Gemma-4     & 60\% / 152\,s & 59\% / 590\,s \\
Medium & 53\% / 279\,s & 40\% / 620\,s & Granite-4.2 & 41\% / 159\,s & 34\% / 625\,s \\
Heavy  & 52\% / 378\,s & 42\% / 632\,s & Mixed$^{*}$ & 49\% / 29\,s & 47\% / 268\,s \\
\bottomrule
\end{tabular}}
\vspace{-.1in}
\end{table}
\textbf{Generality across hardware and model pools.}
We further evaluate \textsc{SymbioSys} across different
hardware $\mathcal{H}$ and model pools $\mathcal{M}$
(Table~\ref{tab:amd}).
We compare against AFlow + HW-Router.
On heterogeneous AMD GPUs (MI300X and MI250),
\textsc{SymbioSys} improves quality by 10--13 points
while reducing mean JCT by 1.7--2.4$\times$.
Across additional model families on MI300X,
it also improves both quality and JCT.

\section{Related Work}
\label{sec:related}
\textbf{Agentic workflow development and optimization.}
LangGraph~\cite{langgraph} and AutoGen~\cite{autogen}
support developer-defined workflows.
AFlow~\cite{aflow} automates workflow search per
application, while AgentSlimming~\cite{chen2026agentslimming}
and Agentless~\cite{xia2025agentless} simplify workflows
to reduce cost.
MASFly~\cite{masfly} adds task-specific generation and
runtime adaptation, yet can incur much longer JCT
without better quality (\S\ref{sec:prelim-capability}).
More fundamentally, even an effective workflow
may not be cost-efficient when model
latency or cost changes (\S\ref{sec:prelim-elastic}).
\textsc{SymbioSys} instead learns which work each task
needs and adapts it to serving resources.

\textbf{LLM serving systems.}
Existing systems improve inference efficiency through
batching, caching, and scheduling~\cite{orca2022,
kwon2023vllm,zheng2024sglang,sarathiserve2024,
distserve2024,mooncake2025,goel2026qoserve}.
Multi-model serving further optimizes resource sharing,
model allocation, and routing~\cite{prism,aegaeon2025,
routellm,hwrouter,irtrouter}.
Recent systems exploit workflow structures to
improve agentic serving~\cite{parrot2024,agentix2026,
thunderagent2026,yu2026pythia}.
These approaches optimize how given workloads execute,
not the work requested; \textsc{SymbioSys} adapts
workflows to tasks and resources.

\textbf{Cross-layer workflow optimization.}
Murakkab~\cite{chaudhry2026murakkab} jointly
optimizes workflow and resource configurations,
while Dyserve~\cite{qian2026dyserve} adapts model,
verification policy, and backend choices only for a fixed workflow.
However, their profile-guided optimizations do not
identify which workflow steps an individual task
actually needs.
\textsc{SymbioSys} closes this gap by learning from
task-level successes and failures to reshape workflows
(\S\ref{sec:prelim-independent}).
\section{Conclusion}
Optimizing how a workflow executes is not enough
when the workflow itself may request unnecessary work
or miss steps essential to task quality.
\textsc{SymbioSys} addresses this gap by learning from
past executions to adapt workflow structure, effort,
and model selection to each task and available resources, without online search or fine-tuning.
On GPU serving platforms, it matches or exceeds the best
baseline's quality at every load level with up to 2.5$\times$
lower mean JCT than the fastest baseline, with gains across hardware and LLM families.
On commercial APIs, it approaches the best-performing
Claude model's quality at up to 2.1$\times$ lower cost.
More broadly, efficient LLM serving requires shaping
workload demand, not just optimizing how it is served.

\bibliographystyle{mlsys2025}
\bibliography{example_paper}

\section*{AI Usage Disclosure}
The research ideas, problem formulation, and system design
are the authors' own. We used AI tools for literature search,
and Claude Code and Codex to implement our research ideas and
framework design specifications, run the experiments, and edit
the text. An LLM also serves as the teacher in \textsc{SymbioSys}'s
offline learning (\S\ref{sec:design}). The authors reviewed all
AI-assisted outputs and are fully responsible for the content of
this paper, including its code, results, and claims.

\clearpage
\makeatletter\setlength{\@fptop}{0pt}\setlength{\@fpsep}{14pt plus 2pt}\setlength{\@fpbot}{0pt plus 1fil}\setlength{\@dblfptop}{0pt}\setlength{\@dblfpsep}{14pt plus 2pt}\setlength{\@dblfpbot}{0pt plus 1fil}\makeatother

\appendix
\renewcommand{\thetable}{A\arabic{table}}
\renewcommand{\thefigure}{A\arabic{figure}}
\renewcommand{\theHtable}{A\arabic{table}}
\renewcommand{\theHfigure}{A\arabic{figure}}
\setcounter{table}{0}
\setcounter{figure}{0}

This appendix gives the details behind the experiments of the
main paper. Appendices~\ref{app:benchmarks}--\ref{app:serving}
describe the benchmarks, models, and load. Appendices~\ref{app:learning}
and~\ref{app:baselines} give the settings of offline learning and
of the baselines. Appendices~\ref{app:operators}--\ref{app:composer}
describe what the LLM composer sees and what it costs.
Appendix~\ref{app:exp1} lists the full end-to-end results, and
Appendix~\ref{app:amd} the setup of the AMD experiments.

\section{Benchmarks and Metrics}
\label{app:benchmarks}

\subsection{Benchmarks}
\label{app:bench-list}
Table~\ref{tab:app-benchmarks} lists our eight benchmarks. Six run
on the GPU serving platform and two on commercial APIs.

\begin{table}[t]
\centering
\footnotesize
\setlength{\tabcolsep}{2pt}
\caption{\textbf{Benchmarks and quality metrics.} The upper six
run on the GPU serving platform, the lower two on commercial APIs.}
\label{tab:app-benchmarks}
\begin{tabular}{@{}llll@{}}
\toprule
Benchmark & Setting & Metric & Score \\
\midrule
BrowseComp-Plus & Deep research & Judge accuracy & 0/1 \\
HotpotQA & Multi-hop QA & F1 & $[0,1]$ \\
FanOutQA & Open-book QA & Loose accuracy & $[0,1]$ \\
HumanEval-Pro & Coding & Pass@1 & 0/1 \\
BigCodeBench-Instruct & Coding & Pass@1 & 0/1 \\
TravelPlanner & Planning & Final pass & 0/1 \\
\midrule
HLE & Expert QA & Judge accuracy & 0/1 \\
SciCode & Scientific coding & Sub-step pass & $[0,1]$ \\
\bottomrule
\end{tabular}
\end{table}

\begin{itemize}\setlength{\itemsep}{1pt}
\item \textbf{BrowseComp-Plus} uses a local corpus of 100K documents
and a Qwen3-Embedding-8B retriever.
\item \textbf{HotpotQA} uses the distractor setting: each question
comes with ten paragraphs.
\item \textbf{FanOutQA} uses the official September 2023 Wikipedia dump.
\item \textbf{HumanEval-Pro and BigCodeBench-Instruct} use their
official execution evaluators. For BigCodeBench-Instruct this is the
v0.1.4 Docker harness.
\item \textbf{TravelPlanner} uses the validation split, the official
tools and database, and the official final plan checker.
\item \textbf{HLE} (Humanity's Last Exam) and \textbf{SciCode} run on
the commercial Claude model pool.
\end{itemize}

\subsection{Task Sets}
\label{app:tasks}
Each benchmark has 20 offline learning tasks. They are sampled
independently of the evaluation tasks (random seed 20261014 for the
offline tasks, seed 9 for the evaluation tasks). All learning-based
methods use the same offline tasks.

On the GPU serving platform, each benchmark has 100 unique evaluation
tasks (600 in total). On commercial APIs, HLE and SciCode have 50
evaluation tasks each. Evaluation tasks do not overlap with the
offline learning, development, or calibration data. Every method is
evaluated on the same tasks. At heavy load some tasks are sent twice
(Appendix~\ref{app:load}); each repeat is run and scored on its own,
but it does not add a new unique task.

\subsection{Quality}
\label{app:quality}
Each metric gives one score in $[0,1]$ per task.
\begin{itemize}\setlength{\itemsep}{1pt}
\item \textbf{BrowseComp-Plus}: an answer is graded correct or
incorrect with the official judge prompt and Qwen3-32B as the judge.
\item \textbf{HotpotQA}: the official token-level F1 score between the
answer and the reference.
\item \textbf{FanOutQA}: the official loose accuracy, i.e., the
fraction of reference sub-answers that appear in the answer after the
official normalization.
\item \textbf{Coding}: a task scores 1 only if all official tests pass.
\item \textbf{TravelPlanner}: a task scores 1 only if the plan passes
every commonsense and hard constraint of the official checker.
\item \textbf{HLE}: answers are graded with the official HLE judge
prompt and Claude Opus~5.5 as the judge.
\item \textbf{SciCode}: a task scores the fraction of its testable
sub-steps that pass the official tests.
\end{itemize}

A benchmark's quality is the mean task score over its evaluation
tasks, in percent. A request that is unfinished at its 900\,s time limit
(Appendix~\ref{app:jct}) or that fails inside a system scores zero
and stays in the denominator. The overall quality on the GPU serving
platform is the plain mean of the six benchmark qualities, so each
benchmark has equal weight. The same scorer is used for every system.

\section{Models, Serving Platform, and Load Generation}
\label{app:serving}

\subsection{GPU Serving Platform}
\label{app:gpu}
The experiments run on one node with eight NVIDIA B200 GPUs (183\,GB
each), with CUDA~13.0, PyTorch~2.13, and vLLM~0.31.0. Table~\ref{tab:app-models} lists the
three Qwen models and how they are served.

\begin{table}[t]
\centering
\footnotesize
\setlength{\tabcolsep}{3pt}
\caption{\textbf{Models on the GPU serving platform.}
Total and active parameters, inference precision (Prec.),
and tensor parallelism (TP, the number of GPUs per instance).}
\label{tab:app-models}
\begin{tabular}{@{}llrrrr@{}}
\toprule
Size & Model & Total & Active & Prec. & TP \\
\midrule
Small (S) & Qwen3.6-35B-A3B & 35B & 3B & BF16 & 1 \\
Medium (M) & Qwen3.8-27B & 27B & 27B & FP8 & 1 \\
Large (L) & Qwen3.8-Flash-Next & 125B & 6B & FP8 & 2 \\
\bottomrule
\end{tabular}
\end{table}

The small and large models are mixture-of-experts models; the medium
model is dense. The medium and large models use speculative decoding
with multi-token prediction (MTP-3). All three models use a maximum
context length of 131,072 tokens, with prefix caching on.

The node runs one dedicated instance of each model and keeps an elastic
GPU pool shared by the models' elastic replicas (Appendix~\ref{app:provisioning}).
A separate GPU hosts the BrowseComp-Plus judge and retrieval service.
We keep the Qwen models' default thinking settings: thinking is on for
all three models (except for the LLM composer, Appendix~\ref{app:composer}), and the default reasoning effort of the medium and
large models is xhigh, the Qwen default. Each model call may output up to 32,768 tokens,
within the context limit. All methods use the same serving
configuration and the same run cutoff (Appendix~\ref{app:jct}).

\subsection{Commercial Claude Model Pool}
\label{app:claude}
We evaluate Claude Haiku~5.5, Sonnet~5.5, Opus~5.5, and Fable~5.1
through commercial APIs. The default reasoning effort is xhigh;
\textsc{SymbioSys} can change the effort of each step according to
task requirements and user preferences. The API provider manages model
execution and resource allocation. We compute inference cost from the
input and output token usage and the corresponding API prices.

\subsection{Load Levels}
\label{app:load}
Each run injects requests over a 300\,s window: 300, 600, or 900
requests for light, medium, or heavy load. For a request count $N$,
the arrival times are $N$ independent draws from
$\mathrm{Uniform}(0,300)$, sorted. This is the same as a Poisson
process with a constant rate, conditioned on $N$ arrivals.

The six benchmarks contribute equally to every load level. Light load
uses 50 tasks per benchmark and medium load uses 100. Heavy load sends
150 requests per benchmark: the 100 tasks plus 50 repeats, each run
independently.

Every method replays the same arrival trace and starts from an idle
serving cluster. Before each run we load the models, check that they
are ready, and check that the cluster is idle.

\subsection{Latency Metrics and Run Cutoff}
\label{app:jct}
Job completion time (JCT) runs from a request's arrival to its final
answer. It includes queueing, model inference, tool execution, routing,
and the LLM composer's time.

Each request has a 900\,s time limit. A request still unfinished
900\,s after its arrival receives zero quality and a JCT of 900\,s.
Since all requests arrive in the first 300\,s, a run ends by 1200\,s
at the latest. In the tables, $\geq$ marks JCT values that are lower
bounds because of this limit.

We report task quality, mean, median (p50), and tail (p95) JCT,
and the share of calls on each model
(Fig.~9 and Table~3 of the main paper, and Tables~\ref{tab:app-exp1-light}--\ref{tab:app-exp1-heavy}). Each
configuration is run three times, and we report the mean over the
runs.

\subsection{Resource Provisioning}
\label{app:provisioning}
All systems on the GPU serving platform use the same reactive
autoscaling policy with the following settings. The gateway looks at
the last 60\,s. It wakes a model's elastic replica when the mean number
of in-flight requests per awake replica reaches 4, 3, or 4 (small,
medium, or large model) and the model's slowdown has been at least
$3\times$ for 30\,s. It puts the replica back to
sleep when in-flight requests per replica stay at or below 1 for
60\,s. Two scaling events are at least 60\,s apart, and a woken
replica stays awake for at least 180\,s.

\section{Offline Learning Settings}
\label{app:learning}

\subsection{Shared Settings}
\label{app:learn-shared}
\textsc{SymbioSys}, AFlow, and MASFly learn from the same 20 offline
tasks per application (Appendix~\ref{app:tasks}). Claude Opus~5.5 is
the teacher for all three methods and for both stages of
\textsc{SymbioSys}. The workflows themselves run on the evaluated
model pool. The offline tasks never overlap with the evaluation tasks.

\subsection{Stage I}
\label{app:stage1}
Stage~I runs $K_{\mathrm I}=20$ rounds of workflow exploration per
application. The eligible set $\mathcal N$ holds the four best
candidates. Parent selection uses $\lambda=0.3$ (the share of uniform
random choice) and $\alpha=0.2$ in Eq.~(4) of the main paper ($q_i$ in
percent). Each
candidate is evaluated once on the offline tasks. The teacher sees every task's answer, correct answer, and
execution trajectory, for both failed and successful runs. At the end,
the three best candidates are each run twice more, and the one with
the highest three-run mean quality is kept as the workflow
template $\mathcal T_a$ and principles $\mathcal R_a$.

\subsection{Stage II}
\label{app:stage2}
Stage~II follows \S3.4 of the main paper. It learns capability
knowledge $\mathcal K_a$ and adaptation guidelines $\mathcal G_a$ by
running workflows under sampled congestion scenarios. Congestion is
created with real background requests, not simulated latencies.

\textbf{Search budget.} At most $K_{\mathrm{II}}=5$ rounds per serving
scenario, and at most $J_{\mathrm{II}}=5$ scenarios.

\textbf{Which models are congested.} A model counts as frequently used
when it receives at least $\tau_u=0.2$ of the LLM calls. Background
load goes to frequently used models, starting with the strongest model
used by Stage~I. As adaptations move calls to smaller models, the
scenarios also congest the smaller models, alone and together with
the large model.

\textbf{How strong the congestion is.} These congestion levels are
for learning only; they are separate from the light, medium, and
heavy evaluation loads (Appendix~\ref{app:load}). For the large model,
the moderate level ($\rho_{\mathrm{mid}}$, about $2\times$) keeps 32
background requests in flight, and the high level
($\rho_{\mathrm{high}}$, about $4\times$) keeps 64, or 96 for the
BrowseComp-Plus example in Fig.~8 of the main paper. Each
background request has its own synthetic prompt of about 600 words and
generates 1{,}024 tokens.

\textbf{Quality tolerance.} $\epsilon_Q=0.05$, i.e., one task in 20,
compared with the unadapted Stage~I workflow under the same scenario.

\subsection{Teacher Prompts}
\label{app:teacher-prompts}
In both stages the teacher receives one prompt per round. We
summarize its parts below.

\textbf{Stage~I teacher.}
\emph{Inputs:} the operators $\mathcal O$ with their parameters
(Appendix~\ref{app:operators}); the preferences $p_a$; the parent
candidate $\Theta_{a,\mathrm I}^{(i)}=(\mathcal T_a^{(i)},\mathcal R_a^{(i)})$ and
the quality and cost of all explored candidates; and execution
feedback on each task in $\mathcal D_a^{\mathrm{off}}$ (its scores
across candidates, executed steps, execution trajectory, and the
evaluation log of failures).
\emph{Instructions:} add the capability that failures lack and remove
work that successes did not need; condition principles only on task
features visible before execution; treat isolated changes between
candidates as noise; never mention task-specific entities.
\emph{Output:} the child candidate $\Theta_{a,\mathrm I}^{(k)}$,
i.e., a revised template $\mathcal T_a^{(k)}$ and principles $\mathcal R_a^{(k)}$,
with a short analysis.

\textbf{Stage~II teacher.}
\emph{Inputs:} the serving scenario (the congested model and its
slowdown) and the serving state $s_t$; the preferences $p_a$; the
operators $\mathcal O$; the workflow from
$\Theta_{a,\mathrm I}$ with the model and prompt of each step; the
current $\Theta_{a,\mathrm{II}}=(\mathcal K_a,\mathcal G_a)$; and
execution feedback on $\mathcal D_a^{\mathrm{off}}$ against the
unadapted workflow in the same scenario (correctness, latency, cost,
and each step's model, effort, time, and output length).
\emph{Instructions:} propose one edit to $\mathcal K_a$ and/or $\mathcal G_a$
that changes how the composer sets model selection $\mu$, effort $\eta$, and workflow structure, keeping quality within $\epsilon_Q$
while reducing latency.
\emph{Output:} the edited $\mathcal K_a$ and $\mathcal G_a$ with a short diagnosis.

\section{Baselines}
\label{app:baselines}

\label{app:base-routers}
We use the official implementations of ReAct, MetaGPT, AFlow, MASFly,
HW-Router, and IRT-Router. Every workflow is run with all calls on the
large model (Fixed~(L)). AFlow and MASFly are also run with each of
the two routers, and ReAct and MetaGPT with HW-Router.

AFlow searches for 20 rounds, and MASFly runs three iterations of its
optimization procedure (PEP). We report their learning costs
separately (Table~2 of the main paper) instead of forcing equal
execution budgets.

Both routers are recalibrated for our three models, without using any
evaluation task. IRT-Router's quality model is refit on the three
models' labels for calibration items that are disjoint from the
evaluation tasks. HW-Router's latency predictor is refit on 27{,}431
calls measured on our serving stack at 22 load levels (idle,
single-model sweeps up to 400 concurrent requests, and mixed loads),
so that it covers the loads of our experiments.

All baseline combinations use the same serving backend, models, tool
interfaces, decoding constraints, arrival traces, and run cutoff.

Murakkab is configured as in its paper.
For each application, an LLM orchestrator (Claude Opus~5.5) builds
one workflow graph from a description of the subtasks and a library of
components (the models, AFlow's operators, and the tools), without
seeing any task. Its original profiling of workflow configurations
would use far more LLM calls than the other methods' learning, so for
fairness we cap it at 600 executions per benchmark on the 20 offline
tasks, a budget of similar scale to the other methods' learning. A mixed-integer linear program (MILP) then
picks, for each load level, the cheapest configuration that reaches
the profiled quality tier, given the measured model throughput and the
level's arrival rate. The chosen workflow runs as planned and is
re-planned if the arrival rate over 60\,s differs from the planned
rate by more than 50\%.

\section{Operators}
\label{app:operators}
\begin{table*}[t]
\centering
\caption{\textbf{Representative operators.} Each application uses a
subset with its own tools. ``Prompt'' says whether the default prompt is
written by the teacher or taken from AFlow's operator library.}
\label{tab:app-operators}
\small
\begin{tabular}{@{}l p{8.6cm} l l@{}}
\toprule
Operator & What it does & Parameter & Prompt \\
\midrule
\textsc{Search} & Writes queries or tool actions, runs them with the application's tools, and appends the results; repeated per round. & rounds 0--3 & teacher \\
\textsc{Decompose} & Writes sub-questions or a plan for the main step. & on/off & teacher \\
\textsc{Answer} / \textsc{Generate} / \textsc{Plan} & Main step that produces the output, with parallel samples; always runs. & samples 1--3 & teacher \\
\textsc{Ensemble} & Picks the most consistent of several candidates. & -- & AFlow \\
\textsc{Review} & Verifies and corrects the output. & on/off & teacher \\
\textsc{Test} & Runs public tests in a sandbox and repairs the code on failure (coding). & loops 0--3 & AFlow \\
\bottomrule
\end{tabular}
\end{table*}
An operator $o\in\mathcal O$ is a reusable step type. Unless noted
otherwise, it is one LLM call with a default role prompt, sometimes
with a tool, and it has a small number of tunable parameters
(Table~\ref{tab:app-operators}).

The first Stage~I workflow uses only the \textsc{Answer} operator (\textsc{Generate} for coding, \textsc{Plan} for TravelPlanner)
with an empty prompt; this matches AFlow's initial workflow. The
Stage~I teacher turns on other operators by writing their prompts and
defaults. Operators that come with AFlow's official prompts
(e.g., \textsc{Ensemble} and \textsc{Test}) are used
unchanged. Both the teacher and the LLM composer see the descriptions
in Table~\ref{tab:app-operators}.

Each LLM operator also has an editable prompt and reasoning effort,
set per step by the workflow's effort $\eta$; its model is set by the
model selection $\mu$. Stage~II learns to adapt both.

\section{Serving State Shown to the LLM Composer}
\label{app:state}
\begin{table}[t]
\centering
\caption{\textbf{Fields of the serving-state table} (one row per model).}
\label{tab:app-state}
\small
\begin{tabular}{@{}p{3.0cm}p{4.6cm}@{}}
\toprule
Field & Meaning \\
\midrule
Requests in flight & Requests currently being served \\
Queued requests & Requests waiting for a slot \\
Relative cost & Slowdown $\times$ idle per-token time, relative to the idle large model \\
Remaining capacity & high / some / none, from load and slowdown \\
Prompt-processing load & Recent prompt-token rate over offline-measured capacity \\
Long prompts & Prompts of at least 8{,}000 tokens in the last 60\,s \\

\bottomrule
\end{tabular}
\end{table}

\begin{table}[t]
\centering
\caption{\textbf{Example serving state} received by the LLM composer
during a medium-load run,  with the large model congested.}
\label{tab:app-state-ex}
\footnotesize
\setlength{\tabcolsep}{2.5pt}
\begin{tabular}{@{}lrrrlrr@{}}
\toprule
Model & \shortstack[r]{In\\flight} & Queued & \shortstack[r]{Rel.\\cost} & Capacity & \shortstack[r]{Prompt\\load} & \shortstack[r]{Long\\prompts} \\
\midrule
Largest & 54 & 0 & 9.84 & none & 1.07 & 74 \\
Medium  & 11 & 0 & 3.28 & none & 6.79 & 19 \\
Small   &  6 & 0 & 1.16 & some & 0.09 & 18 \\
\bottomrule
\end{tabular}
\end{table}

The gateway summarizes the serving state $s_t$ as a small table with
one row per model. Rows are labeled by size (largest, medium, small),
not by deployment name. The table is recomputed from the gateway's
request log over the last 60\,s each time a task is composed; tasks
composed at the same moment get the same table.
Table~\ref{tab:app-state} lists the fields. The main ones are
defined as follows; the slowdown enters the table through the
relative cost and remaining capacity.
\begin{itemize}\setlength{\itemsep}{1pt}
\item \textbf{Slowdown} $\rho_m$ is the median per-token latency of
recent requests, including queueing and prompt processing, divided by
the same model's idle per-token latency.
\item \textbf{Relative cost} is $\rho_m$ times the model's idle
per-token latency, divided by the large model's idle per-token latency. The idle large
model therefore has cost $1$. This puts models of different speed on
one scale.
\item \textbf{Remaining capacity} is \emph{high} when a model has at
most two requests in flight and a slowdown below $1.5\times$,
\emph{some} when its slowdown is below $2\times$, and \emph{none}
otherwise.
\item \textbf{Prompt-processing load} is the rate of prompt tokens the
model processed in the window, divided by its prompt-processing
capacity measured offline.

\end{itemize}

Below the model rows, the table lists each step of the workflow
template with its default model. From the capability knowledge
$\mathcal K_a$, it also states whether each smaller model can run
that step: capable, capable with a check, or not capable. The
adaptation guidelines $\mathcal G_a$ explain how to read these fields.
Table~\ref{tab:app-state-ex} shows the
model rows the composer received in one medium-load run.

\section{LLM Composer Settings and Overhead}
\label{app:composer}
\textbf{Settings.} On the GPU serving platform, the LLM composer runs
on the medium model with thinking disabled and temperature 0. Its input includes the serving-state table of
Appendix~\ref{app:state}, computed over the last 60\,s.

\textbf{Prompt.}
\emph{Inputs:} the task $x$ and a few features computed from its
text; the preferences $p_a$; the experience
$\Theta_a=(\Theta_{a,\mathrm I},\Theta_{a,\mathrm{II}})$, i.e., $\mathcal T_a,\mathcal R_a,\mathcal K_a,\mathcal G_a$; and
the serving state $s_t$ (Appendix~\ref{app:state}).
\emph{Instructions:} starting from $\mathcal T_a$, apply the
principles $\mathcal R_a$ that match the task, then adapt to $s_t$
following $\mathcal G_a$, moving a step only to a model that
$\mathcal K_a$ rates as capable, or capable with a check (adding the check).
\emph{Output:} the workflow $w_x=(V,E,\eta,\mu)$ as a JSON object
(Fig.~\ref{fig:app-json}).

\begin{figure}[t]
\centering
\scriptsize
\setlength{\tabcolsep}{0pt}
\fbox{\begin{tabular}{@{}l@{\hspace{12pt}}l@{}}
\texttt{\{"steps": [} & \\
\texttt{~\{"operator":~~"$o$",} & $v\in V$, $o\in\mathcal O$ \\
\texttt{~~"after":~~~~~["$v'$", \ldots],} & $E$ \\
\texttt{~~"parameters":\{"$\langle$name$\rangle$": $\langle$val$\rangle$\},} & parameters \\
\texttt{~~"effort":~~~~\{"instructions": "\ldots",} & $\eta(v)$ \\
\texttt{~~~~~~~~~~~~~~~"reasoning": "\ldots"\},} & \\
\texttt{~~"model":~~~~~"$m$"\},} & $\mu(v)=m\in\mathcal M$ \\
\texttt{~\ldots]\}} & \\
\end{tabular}}
\caption{\textbf{Output of the LLM composer} (simplified view; fields
that do not apply to a step are omitted).}
\label{fig:app-json}
\end{figure}

\textbf{Overhead.} The composer is called once per task, before the
workflow runs, and its time is part of the task's JCT.
Table~\ref{tab:app-composer} gives the composer's time and tokens per
task, averaged over the three \textsc{SymbioSys} runs at each load
level of Fig.~9 of the main paper. Table~\ref{tab:app-composer-input}
splits the composer's input into its parts at medium load. The token
counts per part are approximate (split in proportion to characters),
and they are nearly the same at every load level.

\begin{table*}[t]
\centering
\begin{minipage}[t]{0.48\textwidth}
\centering
\footnotesize
\setlength{\tabcolsep}{4pt}
\caption{\textbf{LLM composer time and tokens per task} (mean over
three runs; shares are relative to the whole task).}
\label{tab:app-composer}
\begin{tabular}{@{}lrrr@{}}
\toprule
 & Light & Medium & Heavy \\
\midrule
Time, mean (s) & 0.9 & 2.3 & 3.6 \\
Time, p95 (s) & 1.9 & 5.8 & 8.5 \\
Share of mean JCT & 3.9\% & 6.6\% & 6.3\% \\
Input tokens & 4{,}540 & 4{,}554 & 4{,}554 \\
Output tokens & 156 & 265 & 298 \\
Share of the task's input tokens & 18.6\% & 18.8\% & 18.7\% \\
Share of the task's output tokens & 10.1\% & 14.3\% & 16.4\% \\
\bottomrule
\end{tabular}
\end{minipage}\hfill
\begin{minipage}[t]{0.48\textwidth}
\centering
\footnotesize
\setlength{\tabcolsep}{4pt}
\caption{\textbf{Parts of the LLM composer's input} (tokens per
task, medium load). Token counts are rounded per-task means, and shares are rounded to whole percents.}
\label{tab:app-composer-input}
\begin{tabular}{@{}lrr@{}}
\toprule
Input part & Tokens & Share \\
\midrule
Workflow template and principles ($\mathcal T_a$, $\mathcal R_a$) & 644 & 14\% \\
Capability knowledge ($\mathcal K_a$) & 134 & 3\% \\
Adaptation guidelines ($\mathcal G_a$) & 1{,}700 & 37\% \\
Serving state ($s_t$) & 199 & 4\% \\
Operator descriptions ($\mathcal O$) & 743 & 16\% \\
Task input & 383 & 8\% \\
Instructions and output format & 752 & 17\% \\
\midrule
Total & 4{,}554 & 100\% \\
\bottomrule
\end{tabular}
\end{minipage}
\end{table*}

\section{Full End-to-End Results}
\label{app:exp1}
Tables~\ref{tab:app-exp1-light}--\ref{tab:app-exp1-heavy} list every
value shown in Fig.~9 of the main paper, with 95\% confidence
intervals, plus the median JCT. Each interval is
obtained by resampling 10,000 times: each resample picks one of the
method's runs at random and then resamples its tasks with replacement
within each benchmark.

\begin{table*}[t]
\centering\footnotesize
\setlength{\tabcolsep}{5pt}
\caption{\textbf{Full end-to-end results under light load (300 requests; Fig.~9 of the main paper).} Quality (\%), mean, p50, and p95 job completion time (s), with 95\% confidence intervals in brackets. $\geq$: lower bound, because some requests reached the 900\,s per-request limit in at least one run.}
\label{tab:app-exp1-light}
\begin{tabular}{@{}lrrrr@{}}
\toprule
System & Quality (\%) & Mean JCT (s) & p50 JCT (s) & p95 JCT (s) \\
\midrule
ReAct + Fixed (L) & 51.9 [47.0, 56.9] & $\geq$280 [248, 319] & $\geq$214 [178, 261] & $\geq$748 [622, 900] \\
ReAct + HW-Router & 52.1 [47.4, 56.6] & $\geq$149 [132, 168] & $\geq$71 [53, 92] & $\geq$441 [399, 546] \\
\addlinespace[2pt]
MetaGPT + Fixed (L) & 37.4 [32.9, 42.2] & 46 [38, 60] & 38 [31, 52] & 103 [84, 137] \\
MetaGPT + HW-Router & 34.5 [29.5, 39.5] & 36 [31, 43] & 29 [25, 32] & 85 [68, 96] \\
\addlinespace[2pt]
AFlow + Fixed (L) & 59.7 [54.5, 65.0] & 92 [62, 116] & 76 [48, 101] & 237 [174, 290] \\
AFlow + IRT-Router & 56.4 [50.5, 62.7] & 54 [44, 64] & 28 [24, 32] & 280 [101, 354] \\
AFlow + HW-Router & 56.0 [50.9, 61.1] & 42 [32, 52] & 27 [23, 31] & 136 [68, 237] \\
\addlinespace[2pt]
MASFly + Fixed (L) & 59.6 [53.3, 65.2] & $\geq$336 [285, 376] & $\geq$258 [213, 306] & $\geq$833 [693, 900] \\
MASFly + IRT-Router & 50.8 [45.8, 56.0] & $\geq$307 [278, 334] & $\geq$231 [193, 280] & $\geq$878 [774, 900] \\
MASFly + HW-Router & 59.5 [54.2, 64.6] & $\geq$269 [252, 287] & $\geq$205 [182, 239] & $\geq$692 [604, 801] \\
\addlinespace[2pt]
Murakkab & 49.6 [45.1, 54.2] & $\geq$38 [31, 46] & $\geq$16 [14, 20] & $\geq$146 [84, 261] \\
\midrule
\textbf{SymbioSys} & 61.7 [56.9, 66.6] & 23 [19, 26] & 11 [10, 13] & 76 [57, 89] \\
\bottomrule
\end{tabular}
\end{table*}

\begin{table*}[t]
\centering\footnotesize
\setlength{\tabcolsep}{5pt}
\caption{\textbf{Full end-to-end results under medium load (600 requests; Fig.~9 of the main paper).} Quality (\%), mean, p50, and p95 job completion time (s), with 95\% confidence intervals in brackets. $\geq$: lower bound, because some requests reached the 900\,s per-request limit in at least one run.}
\label{tab:app-exp1-medium}
\begin{tabular}{@{}lrrrr@{}}
\toprule
System & Quality (\%) & Mean JCT (s) & p50 JCT (s) & p95 JCT (s) \\
\midrule
ReAct + Fixed (L) & 46.7 [43.2, 50.2] & $\geq$524 [494, 551] & $\geq$503 [433, 574] & $\geq$900 [900, 900] \\
ReAct + HW-Router & 51.7 [47.9, 55.4] & $\geq$267 [244, 288] & $\geq$144 [124, 168] & $\geq$867 [789, 900] \\
\addlinespace[2pt]
MetaGPT + Fixed (L) & 39.7 [36.7, 42.7] & 85 [80, 90] & 73 [70, 78] & 200 [167, 223] \\
MetaGPT + HW-Router & 36.1 [33.4, 39.0] & 91 [74, 102] & 81 [61, 96] & 195 [174, 211] \\
\addlinespace[2pt]
AFlow + Fixed (L) & 62.8 [59.2, 66.3] & 205 [164, 234] & 195 [150, 227] & 404 [329, 458] \\
AFlow + IRT-Router & 57.8 [54.3, 61.1] & $\geq$85 [75, 98] & $\geq$51 [46, 61] & $\geq$320 [193, 426] \\
AFlow + HW-Router & 59.6 [55.7, 63.4] & 85 [72, 104] & 58 [50, 73] & 270 [209, 348] \\
\addlinespace[2pt]
MASFly + Fixed (L) & 53.2 [49.3, 57.0] & $\geq$519 [498, 538] & $\geq$483 [434, 527] & $\geq$900 [900, 900] \\
MASFly + IRT-Router & 48.0 [44.2, 52.2] & $\geq$442 [423, 461] & $\geq$395 [345, 447] & $\geq$900 [900, 900] \\
MASFly + HW-Router & 57.5 [53.6, 61.4] & $\geq$423 [392, 447] & $\geq$359 [292, 418] & $\geq$900 [900, 900] \\
\addlinespace[2pt]
Murakkab & 51.4 [48.4, 54.5] & 92 [84, 100] & 61 [56, 67] & 310 [261, 371] \\
\midrule
\textbf{SymbioSys} & 66.1 [62.8, 69.4] & 34 [32, 37] & 14 [13, 15] & 128 [109, 145] \\
\bottomrule
\end{tabular}
\end{table*}

\begin{table*}[t]
\centering\footnotesize
\setlength{\tabcolsep}{5pt}
\caption{\textbf{Full end-to-end results under heavy load (900 requests; Fig.~9 of the main paper).} Quality (\%), mean, p50, and p95 job completion time (s), with 95\% confidence intervals in brackets. $\geq$: lower bound, because some requests reached the 900\,s per-request limit in at least one run.}
\label{tab:app-exp1-heavy}
\begin{tabular}{@{}lrrrr@{}}
\toprule
System & Quality (\%) & Mean JCT (s) & p50 JCT (s) & p95 JCT (s) \\
\midrule
ReAct + Fixed (L) & 38.2 [35.3, 41.2] & $\geq$623 [600, 644] & $\geq$787 [698, 878] & $\geq$900 [900, 900] \\
ReAct + HW-Router & 51.8 [48.6, 54.9] & $\geq$290 [275, 307] & $\geq$165 [145, 184] & $\geq$900 [888, 900] \\
\addlinespace[2pt]
MetaGPT + Fixed (L) & 39.3 [36.4, 42.0] & 156 [148, 165] & 149 [140, 158] & 316 [293, 337] \\
MetaGPT + HW-Router & 36.5 [34.1, 38.8] & 123 [107, 134] & 107 [90, 120] & 286 [244, 318] \\
\addlinespace[2pt]
AFlow + Fixed (L) & 61.4 [58.5, 64.3] & $\geq$349 [325, 385] & $\geq$378 [349, 419] & $\geq$592 [553, 656] \\
AFlow + IRT-Router & 56.1 [53.3, 58.8] & $\geq$133 [114, 150] & $\geq$86 [77, 96] & $\geq$551 [297, 634] \\
AFlow + HW-Router & 57.2 [54.0, 60.3] & 123 [99, 143] & 91 [62, 118] & 366 [322, 404] \\
\addlinespace[2pt]
MASFly + Fixed (L) & 42.5 [38.6, 46.6] & $\geq$644 [628, 658] & $\geq$752 [688, 805] & $\geq$900 [900, 900] \\
MASFly + IRT-Router & 42.3 [39.5, 45.2] & $\geq$569 [548, 593] & $\geq$628 [566, 701] & $\geq$900 [900, 900] \\
MASFly + HW-Router & 53.2 [50.4, 56.0] & $\geq$497 [480, 512] & $\geq$472 [435, 504] & $\geq$900 [900, 900] \\
\addlinespace[2pt]
Murakkab & 50.8 [48.1, 53.6] & $\geq$87 [80, 94] & $\geq$54 [49, 61] & $\geq$321 [257, 387] \\
\midrule
\textbf{SymbioSys} & 64.2 [61.4, 66.9] & 57 [54, 60] & 27 [26, 28] & 212 [194, 228] \\
\bottomrule
\end{tabular}
\end{table*}
\section{Experiments on AMD GPUs}
\label{app:amd}
This section gives the setup of the AMD experiments in Table~6 of the
main paper.

\subsection{Platforms and Software}
\label{app:amd-platforms}
All AMD platforms run ROCm~7.2.3 and vLLM~0.31.0.
Table~\ref{tab:app-amd-platforms} shows where the small (S), medium
(M), and large (L) models are served. In both configurations, the
BrowseComp-Plus judge, the retriever, and the elastic replicas run on
the remaining GPUs. Before its first run, each configuration measures
its own idle per-token latencies. These are the reference for the
serving state (Appendix~\ref{app:state}) and for the provisioning
policy (Appendix~\ref{app:provisioning}).

\begin{table*}[t]
\begin{minipage}[t]{0.48\textwidth}
\centering

\footnotesize
\setlength{\tabcolsep}{3pt}
\caption{\textbf{AMD GPU configurations.}}
\label{tab:app-amd-platforms}
\begin{tabular}{@{}p{1.9cm}p{5.6cm}@{}}
\toprule
Configuration & GPUs and model placement \\
\midrule
Heterogeneous & One MI300X (192\,GB) and one MI250 node
  (four MI250, 128\,GB each).
  L runs on the MI300X; S and M run on the MI250. \\
\addlinespace[2pt]
MI300X & One node with eight MI300X (192\,GB each).
  S, M, and L run on one MI300X each. \\
\bottomrule
\end{tabular}
\end{minipage}\hfill
\begin{minipage}[t]{0.48\textwidth}
\centering

\footnotesize
\caption{\textbf{Model pools in the AMD experiments.} Qwen (AMD) is
not the Qwen pool of the main experiments.}
\label{tab:app-amd-pools}
\scriptsize

\begin{tabular}{@{}llll@{}}
\toprule
Pool & Small (S) & Medium (M) & Large (L) \\
\midrule
Qwen (AMD)  & Qwen3.5-4B     & Qwen3.5-9B     & Qwen3.8-27B \\
Gemma-4     & Gemma-4-E4B    & Gemma-4-12B    & Gemma-4-31B \\
Granite-4.2 & Granite-4.2-3B & Granite-4.2-8B & Granite-4.2-30B \\
Mixed       & MiniCPM5-2B    & Qwen3.5-9B     & Gemma-4-26B-A4B \\
\bottomrule
\end{tabular}
\end{minipage}
\end{table*}

\subsection{Model Pools}
\label{app:amd-pools}
Table~\ref{tab:app-amd-pools} lists the model pools. The
heterogeneous configuration uses the Qwen (AMD) pool. It is a
different pool from the Qwen models of the main experiments
(Table~\ref{tab:app-models}). The model-family experiments on MI300X
use the other three pools. The BrowseComp-Plus judge is Qwen3-32B, as
in the main experiments.

\subsection{Load Levels}
\label{app:amd-load}
On AMD GPUs, light, medium, and heavy load inject 100, 200, and 300
requests over a 300\,s window. Requests are drawn as evenly as possible from the
six benchmarks and arrive as in the main experiments
(Appendix~\ref{app:load}). Every system receives the same requests at
the same times. The model-family experiments use medium load.

\subsection{Learning and Baselines}
\label{app:amd-learning}
\textsc{SymbioSys} is learned with the same Stage~I and Stage~II
procedure, settings, and offline tasks as in the main experiments
(Appendix~\ref{app:learning}). The baselines use the same workflows as in the main experiments, with
HW-Router recalibrated for each AMD configuration and model pool.

\end{document}